\pdfoutput=1
\documentclass[journal,twoside,web]{ieeecolor}
\usepackage{generic}
\usepackage{etoolbox}

\makeatletter
\patchcmd{\@maketitle}{\Huge\sf\@title}%
  {\huge\rmfamily\fontseries{bx}\selectfont\@title}%
  {}{\PackageError{paper}{Title font patch failed}{}}
\patchcmd{\@maketitle}{\sublargesize\sf\@author\centerline\@specialpapernotice\par}%
  {\sublargesize\sf\@author\par\@specialpapernotice\par}%
  {}{\PackageError{paper}{Author line patch failed}{}}
\patchcmd{\abstract}{\@IEEEgobbleleadPARNLSP}%
  {\fontsize{9}{11}\rmfamily\fontseries{bx}\selectfont\@IEEEgobbleleadPARNLSP}%
  {}{\PackageError{paper}{Abstract font patch failed}{}}
\makeatother
\usepackage{cite}
\usepackage{amsmath,amssymb,amsfonts}
\usepackage{mathrsfs}
\usepackage{graphicx}
\usepackage{array}
\usepackage{textcomp}
\makeatletter
\let\NAT@parse\@undefined
\makeatother

\definecolor{paperblue}{rgb}{0,0,1}
\makeatletter
\newcommand*{\paperpatch}[3]{%
  \patchcmd{#1}{#2}{#3}{}{\PackageError{paper}{Cannot patch \string#1}{Check the template definition.}}}
\paperpatch{\@begintheorem}{\item[}{\item[\MakeLinkTarget{\@currentcounter}\color{paperblue}}
\paperpatch{\@opargbegintheorem}{\item[}{\item[\MakeLinkTarget{\@currentcounter}\color{paperblue}}
\paperpatch{\proof}{\itshape}{\itshape\color{paperblue}}
\def\fnum@figure{{\color{paperblue}\sf Fig.~\thefigure}}
\def\fnum@table{{\color{paperblue}\sf TABLE~\thetable}}
\paperpatch{\@makecaption}{.\color{black}\normalcolor~~}{.~~}
\paperpatch{\@makecaption}{.\color{black}\normalcolor~~}{.~~}
\paperpatch{\@makecaption}{\fi\fi\fi\color{black}}{\fi\fi\fi}
\paperpatch{\thebibliography}{\section*{\color{black}}}{\section*{References}}
\renewcommand*{\@biblabel}[1]{\textcolor{paperblue}{[#1]}}

\renewcommand*{\eqref}[1]{\hyperref[#1]{\textup{\tagform@{\ref*{#1}}}}}
\makeatother
\usepackage[colorlinks=true,allcolors=paperblue]{hyperref}
\hypersetup{pdftitle={Helly Numbers of Reach--Avoid Games},pdfauthor={Taotao Zhao and Zhijian Ji}}
\newcommand{\PaperDOI}[1]{\href{https://doi.org/#1}{DOI:~\nolinkurl{#1}}}

\newenvironment{propositionparts}
  {\renewcommand*{\theenumi}{\roman{enumi}}%
   \begin{enumerate}}
  {\end{enumerate}}
\newcommand*{\partref}[1]{\hyperref[#1]{(\ref*{#1})}}
\newcommand*{\proppartref}[2]{\hyperref[#2]{\autoref*{#1}(\ref*{#2})}}
\newcommand*{\Step}[1]{\textit{\textcolor{paperblue}{#1}}}
\newcounter{hyp}
\renewcommand*{\thehyp}{H\arabic{hyp}}
\newcommand*{\hypitem}[1]{\refstepcounter{hyp}\item[\textcolor{paperblue}{(\thehyp)}]\textit{#1}}
\newcommand*{\hypref}[1]{\hyperref[#1]{(\ref*{#1})}}
\graphicspath{{figures/}}

\newtheorem{assumption}{Assumption}
\newtheorem{definition}{Definition}
\newtheorem{problem}{Problem}
\newtheorem{proposition}{Proposition}
\newtheorem{lemma}{Lemma}
\newtheorem{theorem}{Theorem}
\newtheorem{corollary}{Corollary}
\newtheorem{remark}{Remark}
\newtheorem{example}{Example}

\newcommand{\Rbb}{\mathbb{R}}
\newcommand{\Ball}{\mathbb{B}}
\newcommand{\Sph}{\mathbb{S}}
\newcommand{\bx}{\mathbf{x}}
\newcommand{\bu}{\mathbf{u}}
\newcommand{\bz}{\mathbf{z}}
\newcommand{\by}{\mathbf{y}}
\newcommand{\bw}{\mathbf{w}}
\newcommand{\be}{\mathbf{e}}
\newcommand{\bq}{\mathbf{q}}
\newcommand{\bd}{\mathbf{d}}
\newcommand{\bX}{\mathbf{X}}
\newcommand{\bvartheta}{\boldsymbol{\vartheta}}
\newcommand{\Pcal}{\mathcal{P}}       
\newcommand{\Dcal}{\mathcal{D}}       
\newcommand{\Wcal}{\mathcal{W}}       
\newcommand{\Ncal}{\mathcal{N}}       
\newcommand{\Fcal}{\mathcal{F}}       
\newcommand{\Info}{\mathcal{I}}       
\newcommand{\Gcal}{\mathcal{G}}       
\newcommand{\Gfrak}{\mathfrak{G}}     
\newcommand{\ind}[1]{\mathbf{1}\big[#1\big]}
\newcommand{\cl}[1]{\overline{#1}}    
\DeclareMathOperator{\dist}{dist}
\DeclareMathOperator{\conv}{conv}
\DeclareMathOperator{\cone}{cone}
\newcommand{\bone}{\mathbf{1}}
\newcommand{\bg}{\mathbf{g}}
\newcommand{\bv}{\mathbf{v}}
\newcommand{\ba}{\mathbf{a}}
\newcommand{\bc}{\mathbf{c}}
\newcommand{\bmid}{\mathbf{m}}        
\newcommand{\Hcal}{\mathcal{H}}       
\newcommand{\Ecal}{\mathcal{E}}       
\newcommand{\Acal}{\mathcal{A}}       
\DeclareMathOperator{\interior}{int}

\usepackage{eso-pic}
\AddToShipoutPictureFG*{\AtPageLowerLeft{\put(0,\LenToUnit{0.27in}){\makebox[\paperwidth][c]{\parbox{0.86\paperwidth}{\centering\scriptsize This work has been submitted to the IEEE for possible publication. Copyright may be transferred without notice, after which this version may no longer be accessible.}}}}}
\begin{document}
\title{Helly Numbers of Reach--Avoid Games}
\author{Taotao~Zhao,~\IEEEmembership{Student Member,~IEEE,}
and Zhijian~Ji,~\IEEEmembership{Senior Member,~IEEE}%
\thanks{This work was supported in part by the National Natural Science Foundation of China under Grants 62373205 and 62033007, in part by the Taishan Scholars Project of Shandong Province of China under Grant tstp20230624, in part by the Taishan Scholars Climbing Program of Shandong Province of China, and in part by the Systems Science Plus Joint Research Program of Qingdao University under Grant XT2024101. \textit{(Corresponding author: Zhijian Ji.)}}%
\thanks{Taotao Zhao and Zhijian Ji are with the Institute of Systems Science, Qingdao University, 308 Ningxia Road, Qingdao, Shandong 266071, China (e-mail: \href{mailto:2025023975@qdu.edu.cn}{2025023975@qdu.edu.cn} and \href{mailto:jizhijian@pku.org.cn}{jizhijian@pku.org.cn}, respectively).}}

\maketitle

\begin{abstract}
Coalition bounds of the form ``at most \textit{d} pursuers suffice'' recur throughout multiplayer reach--avoid games, each with its own proof. This paper shows that they are instances of Helly's theorem and that each source of convexity behind them is indispensable. For pursuers no slower than the evader in a space without obstacles, a coalition wins if and only if the dominance regions of its members and the target region have no common point, so that the minimal winning coalitions are read off the nerve of these sets. This yields the Helly-type reach--avoid (HeRA) framework. For a convex target, the Helly number equals \textit{d}\,+\,1 in \textit{d}-dimensional space, and no speed ratio lowers it. Hence the value is the upper envelope of the values of the subgames with at most \textit{d} pursuers, is an LP-type problem, and is secured by one such subgame along the whole saddle-point trajectory without replanning; the multi-evader assignment becomes a set packing problem with improved approximation ratios. Conversely, the Helly number is infinite for sufficiently slow pursuers, \textit{K} convex targets raise it exactly to \textit{Kd}\,+\,1, and obstacles raise it with the number of components of the free target, in every dimension.
\end{abstract}

\begin{IEEEkeywords}
Combinatorial convexity, differential games, Helly numbers, multiplayer reach--avoid games, nerve complexes, pursuit--evasion.
\end{IEEEkeywords}

\section{Introduction}\label{sec:introduction}
\IEEEPARstart{H}{ow} many pursuers does it take to keep an evader out of a target? Reach--avoid differential games raise this question in safety-critical confrontations between multi-agent teams, such as perimeter defense, target protection and the interception of intruding vehicles~\cite{isaacs1965differential,margellos2011hamilton}. Since the Hamilton--Jacobi--Isaacs (HJI) equation of a multiplayer game suffers from the curse of dimensionality~\cite{mitchell2005time}, the game is decomposed into subgames of a few players, whose outcomes are combined by matching~\cite{chen2017multiplayer,yan2022matching,garcia2021multiple}. The decomposition works because, in every setting studied so far, the answer has been small. Two questions remain open: why it is small, and when it is not.

Most existing studies solve reach--avoid games by geometric methods based on the dominance region of the evader, i.e., the set of points that the evader reaches before the pursuers, which is bounded by an Apollonius circle, a Cartesian oval or a hyperbola branch~\cite{isaacs1965differential,yan2026pursuit,li2026geometric} and generated by isochrones for a pursuer with inertia, in which case it may be nonconvex~\cite{li2025isochron}. The geometric values were verified by parametric optimization in~\cite{lee2024solutions} and shown to be viscosity solutions of the HJI equation without the convexity of the target in~\cite{huang2026value}, and the approach has been extended to Dubins pursuers~\cite{yan2024multiplayer}, flow fields~\cite{deng2024multiple}, obstacles~\cite{yan2025pursuit}, two lifelines~\cite{xu2025optimal} and partial information~\cite{ma2026cooperative}, where a coalition is analyzed through the intersection of the dominance regions of its members.

Remarkably, the same small numbers recur. At most three pursuers are needed in three-dimensional space, by counting the intersection points of the boundaries of the evasion spaces~\cite[Lem.~3.3]{yan2022matching}; at most two Dubins pursuers in the plane, by the bound of~\cite{calafiore2006scenario}, itself proved by Helly's theorem, on the support constraints of a convex program~\cite{yan2024multiplayer}; two pursuers in~\cite[Th.~5]{deng2024multiple} and~\cite[Rem.~6]{yan2025pursuit}; two active defenders, the others remaining still, in~\cite[Th.~5]{li2026geometric}; $2N_g$ pursuers for $N_g$ goal subregions~\cite[Lem.~2]{yan2026pursuit}; three active pursuers at the critical point, by the conic Carath\'eodory theorem~\cite[Cor.~1]{ma2026cooperative}; and at most $n$ defenders in $\Rbb^n$ at states with a positive safety margin, by a local argument at the optimizer~\cite{liu2026coordinated}. However, each bound was derived by an argument tailored to its dominance regions and evaluated at a single state or a single optimizer, several of them hold only for sufficient winning conditions~\cite{yan2024multiplayer,yan2025pursuit,yan2026pursuit}, and the global mechanism behind these numbers has not been identified. Moreover, all of them rest on convexity; for slower pursuers, coordination has been designed by covering~\cite{rivera2024pursuer,wang2026winning}, and whether any bound survives the loss of convexity is unknown.

Such bounds are the subject of combinatorial convexity. By Helly's theorem~\cite{helly1923mengen,eckhoff1993helly}, if every $d+1$ members of a finite family of convex sets in $\Rbb^d$ have a common point, then the whole family has one. Helly-type theorems bound the combinatorial dimension of LP-type problems, which are solved in expected time linear in the number of constraints~\cite{sharir1992combinatorial,amenta1994helly}, and, without convexity, are governed by the topology of the intersections~\cite{amenta1996short,kalai2008leray}. In pursuit--evasion, convexity has entered through the convex hull of the pursuers~\cite{pshenichnyi1976simple}, i.e., through theorems of Carath\'eodory type, which govern capture without a target. However, reaching a target is governed by intersections, i.e., by theorems of Helly type.

This paper answers both questions by introducing Helly numbers into multiplayer reach--avoid games. The target region and the dominance regions of the evader against the pursuers form a family of sets, whose nerve records which subfamilies have a common point. For pursuers no slower than the evader in a space without obstacles, a coalition wins if and only if the dominance regions of its members and the target region have no common point, so that the minimal winning coalitions are the minimal non-faces of the nerve. The Helly number of a class of games is one plus the largest size of a smallest winning coalition, and the resulting theory is called the Helly-type reach--avoid (HeRA) framework. The main contributions are as follows.

First, the outcome of every coalition is reduced exactly to a static intersection problem for all speed ratios not less than one, heterogeneous speeds and capture radii, and every dimension; for equal speeds, where the dominance regions are unbounded, their non-expansion is established by a new recession-direction argument. The Helly number is then determined exactly: it equals $d+1$ in $\Rbb^d$ for a convex target and a space without obstacles, and no speed ratio $\nu\ge1$ lowers it. In contrast to the problem-specific bounds in~\cite{yan2022matching,yan2024multiplayer,deng2024multiple,yan2025pursuit,yan2026pursuit,li2026geometric} and the local active-set arguments in~\cite{liu2026coordinated,ma2026cooperative}, it is a global invariant of a class of games, from which the published bounds, exact or certified, in the plane or in space, follow in a few lines (\autoref{tab:unify}).

Second, the value is shown to be exactly the upper envelope of the values of the subgames with at most $d$ pursuers, with kinks on coalition-switching surfaces, where the constraint qualification of~\cite{lee2024solutions} fails. It has the structure of an LP-type problem of combinatorial dimension at most $d$, whose violation test asks whether a pursuer reaches the critical point of a coalition before the evader, and a basis of at most $d$ pursuers, computed once, secures the value along the whole saddle-point trajectory against every evader, whatever the other pursuers do. The multi-evader assignment becomes a $(d+1)$-set packing problem, which raises the guaranteed fractions of the optimum from $\frac13$ and $\frac12$~\cite{yan2022matching} to nearly $\frac35$ and $\frac34$ in space and in the plane.

Third, each hypothesis is shown to be necessary in every dimension: for slow pursuers, cooperation turns from intersection into covering, and the Helly number is infinite at every fixed speed ratio $\nu\le\frac{1}{10}$ and grows at least like $1/\nu$ even for equal capture radii in the plane; for $K$ convex targets, it equals $Kd+1$ exactly, also for pursuers faster than the evader, so that the bound $2N_g$ of~\cite{yan2026pursuit} is tight; and it grows without bound with the number of components into which obstacles cut the target. In contrast to~\cite{yan2025pursuit}, where convexity is retained by ignoring obstacles, and~\cite{huang2026value}, where it is relaxed without a bound, the price of nonconvexity is thus quantified. To the best of our knowledge, this is the first work that brings Helly numbers into differential games.

\autoref{sec:problem} formulates the game and introduces the dominance nerve and the Helly number. \autoref{sec:convex} determines the Helly number under convexity and derives its consequences, \autoref{sec:beyond} drops the convexity hypotheses one at a time, and conclusions are drawn in \autoref{sec:conclusion}.

\textit{Notation:} $\|\cdot\|$ is the Euclidean norm of $\Rbb^d$, $d\ge2$, $\Ball$ and $\Sph$ are the closed unit ball and the unit sphere, and $\hat\bw=\bw/\|\bw\|$ for $\bw\neq\mathbf{0}$. For $\mathcal{X}\subseteq\Rbb^d$, $\cl{\mathcal{X}}$, $\partial\mathcal{X}$, $\interior\mathcal{X}$ and $\conv\mathcal{X}$ are its closure, boundary, interior and convex hull, and $[\bx,\bz]$ is the segment between $\bx$ and $\bz$. For nonempty $\mathcal{X},\mathcal{Y}\subseteq\Rbb^d$, $\dist(\mathcal{X},\mathcal{Y})=\inf_{\bx\in\mathcal{X},\,\by\in\mathcal{Y}}\|\bx-\by\|$, $\dist(\bz,\mathcal{X})=\dist(\{\bz\},\mathcal{X})$, and $\mathcal{X}+\mathcal{Y}=\{\bx+\by\mid\bx\in\mathcal{X},\ \by\in\mathcal{Y}\}$. For a closed convex set $\mathcal{C}$ and $\bz\in\mathcal{C}$, $0^+\mathcal{C}=\{\bw\mid\bz'+s\bw\in\mathcal{C},\ \forall\,\bz'\in\mathcal{C},\ \forall\,s\ge0\}$ and $N_{\mathcal{C}}(\bz)=\{\bv\mid\bv^{\top}(\bw-\bz)\le0,\ \forall\,\bw\in\mathcal{C}\}$ are its recession cone and normal cone, and $\cone(\cdot)$ is the conic hull, $\cone\emptyset=\{\mathbf{0}\}$. $\bar\be_1,\dots,\bar\be_d$ are the standard unit vectors, $\bone=[1,\dots,1]^{\top}$, and $I$ is the identity matrix. For a finite set $\mathcal{S}$, $|\mathcal{S}|$ is its cardinality and $2^{\mathcal{S}}$ its power set; $\ind{\cdot}$ equals $1$ if the bracketed statement holds and $0$ otherwise. The conventions $\inf\emptyset=+\infty$, $a/0=+\infty$ for $a>0$ and $\bigcap_{i\in\emptyset}\mathcal{X}_i=\Rbb^d$ are adopted.

\section{Dominance, Nerves, and Helly Numbers}\label{sec:problem}

This section formulates the game, reduces the outcome of every coalition to a static intersection problem, and introduces the dominance nerve and the Helly number.

\begin{figure}[!t]
\centerline{\includegraphics[width=0.88\columnwidth]{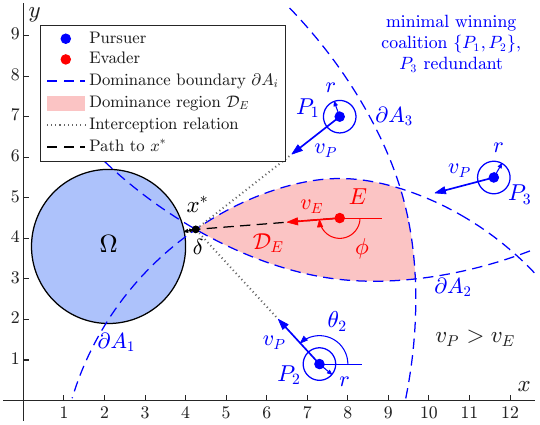}}
\caption{Reach--avoid game in $\Rbb^2$ with three pursuers and an evader ($v_i=1.5$, $v_E=1.3$, $r_i=0.4$). The dashed curves are the boundaries $\partial A_i$ of the dominance regions of the evader against $P_i$, which are Cartesian ovals, and the shaded region is $\Dcal_E=A_1\cap A_2\cap A_3$. Each $A_i$ meets $\Omega$, so that every pursuer alone loses, whereas the point $\bx^*$ of $\cl{\Dcal_E}$ closest to $\Omega$ lies at the distance $\delta=0.291$ from $\Omega$, so that the whole team wins. The coalition $\{P_1,P_2\}$ already wins and $P_3$ is redundant: the minimal winning coalition has $d=2$ members.}
\label{fig:model}
\end{figure}

Consider a reach--avoid differential game in $\Rbb^d$ between a pursuit team and an evader, as illustrated for $d=2$ in \autoref{fig:model}. A nonempty closed target region $\Omega\subset\Rbb^d$ partitions the space into $\Omega$ and the play region $\Omega_{\rm play}=\Rbb^d\setminus\Omega$. The evader $E$ attempts to enter $\Omega$, whereas the pursuers $P_i$, $i\in\Pcal\triangleq\{1,\dots,N\}$, attempt to capture $E$ in $\Omega_{\rm play}$. A subset $C\subseteq\Pcal$ is a coalition, and the game in which only the members of $C$ are present is the subgame of~$C$.

All players are modeled as mass points with simple motion~\cite{isaacs1965differential}. Denote the positions of $P_i$ and $E$ at time $t$ by $\bx_{P_i}(t)\in\Rbb^d$ and $\bx_E(t)\in\Rbb^d$. The dynamics of the players are given by
\begin{subequations}\label{eq:dynamics}
\begin{align}
\dot{\bx}_{P_i}(t)&=v_i\,\bu_{P_i}(t), &\quad \bx_{P_i}(0)&=\bx_{P_i}^{0},\quad i\in\Pcal,\label{eq:dynP}\\
\dot{\bx}_{E}(t)&=v_E\,\bu_{E}(t), &\quad \bx_{E}(0)&=\bx_{E}^{0},\label{eq:dynE}
\end{align}
\end{subequations}
where $\bu_{P_i}(t),\bu_E(t)\in\Ball$ are the control inputs and $v_i,v_E>0$ are the maximal speeds. Pursuer $P_i$ captures $E$ within the capture radius $r_i\ge0$, and its speed ratio is $\nu_i\triangleq v_i/v_E$, $i\in\Pcal$. Heterogeneous speeds and radii are admitted, as in~\cite{lee2024solutions,huang2026value}. The overall state is $\bX=[\bx_{P_1}^{\top},\dots,\bx_{P_N}^{\top},\bx_E^{\top}]^{\top}\in\Rbb^{d(N+1)}$ with the initial value $\bX^0$.

For a coalition $C$, the capture time and the arrival time are $t_c^C=\inf\{t\ge0\mid \|\bx_{P_i}(t)-\bx_E(t)\|\le r_i\ \text{for some}\ i\in C\}$ and $t_\Omega=\inf\{t\ge0\mid \bx_E(t)\in\Omega\}$, and the terminal time is $t_f^C=\min\{t_c^C,t_\Omega\}$, where $t_c^{\emptyset}=+\infty$ by convention. The evader wins against $C$ if it reaches $\Omega$ strictly before being captured, which is indicated by $\omega_C\triangleq\ind{t_\Omega<t_c^C}$; otherwise, the coalition wins. Simultaneous arrival and capture is thus resolved in favor of the pursuers; this convention, together with the strict inequality in \eqref{eq:Ai} below, makes the characterization of \autoref{lem:static} exact. The following assumptions are made.

\begin{assumption}[Speeds and Capture Radii]\label{ass:speed}
The speeds satisfy $v_E>0$ and $v_i>0$, and the capture radii satisfy $r_i\ge0$, for all $i\in\Pcal$.
\end{assumption}

\begin{assumption}[Target Region]\label{ass:target}
The target region $\Omega\subset\Rbb^d$ is nonempty and closed.
\end{assumption}

\begin{assumption}[Initial Configuration]\label{ass:initial}
The initial state satisfies $\bx_E^0\in\Omega_{\rm play}$ and $\|\bx_{P_i}^0-\bx_E^0\|>r_i$ for all $i\in\Pcal$.
\end{assumption}

\autoref{ass:speed} leaves the sign of $\nu_i-1$ free; the speed hypothesis \hypref{hyp:speed} is imposed below and dropped in \autoref{sec:beyond}. \autoref{ass:target} imposes no convexity, so that the multiple goal subregions of~\cite{yan2026pursuit} and the two lifelines of~\cite{xu2025optimal} are included. \autoref{ass:initial} ensures that the game does not terminate at the initial time.

The information available at time $t$ to the pursuers is
\begin{equation}\label{eq:infoP}
\Info_P(t)=\big\{\bX(t),\ \bu_E(t)\big\},
\end{equation}
Accordingly, the class $\Pi_E$ consists of the measurable controls $\bu_E:[0,\infty)\to\Ball$ of the evader, and the class $\Pi_C$ consists of the non-anticipative strategies of the members of $C$~\cite{elliott1972existence,ma2026cooperative}, i.e., the maps from $\Pi_E$ to their measurable controls under which the controls on $[0,t]$ depend only on $\bu_E$ restricted to $[0,t]$; the strategies used below specify them through $\Info_P(t)$. Every pair $(\pi_C,\pi_E)$ thus generates a unique absolutely continuous trajectory of~\eqref{eq:dynamics}. Allowing the pursuers to react to the current control of the evader makes every guarantee of the evader conservative, and it is the information pattern under which the dominance regions below do not expand~\cite{ma2026cooperative,huang2026value}. The winning region of $C$ and that of the evader against $C$ are
\begin{subequations}\label{eq:winning}
\begin{align}
\Wcal_C&=\big\{\bX^0\;\big|\;\exists\,\pi_C\in\Pi_C,\ \forall\,\pi_E\in\Pi_E:\ \omega_C=0\big\},\label{eq:winP}\\
\Wcal_C^E&=\big\{\bX^0\;\big|\;\exists\,\pi_E\in\Pi_E,\ \forall\,\pi_C\in\Pi_C:\ \omega_C=1\big\},\label{eq:winE}
\end{align}
\end{subequations}
which are disjoint by definition. A coalition can leave its additional members idle, and a capture by a subcoalition is a capture by the coalition; hence
\begin{equation}\label{eq:monotone}
C\subseteq C'\ \Longrightarrow\ \Wcal_C\subseteq\Wcal_{C'}\ \ \text{and}\ \ \Wcal_{C'}^E\subseteq\Wcal_C^E.
\end{equation}

Besides the game of kind \eqref{eq:winning}, the game of degree is considered with the closest approach of the evader to the target region as the payoff~\cite{margellos2011hamilton}, $J_C(\bX^0;\pi_C,\pi_E)=\inf_{0\le t\le t_f^C}\dist(\bx_E(t),\Omega)$, which the evader minimizes and the coalition maximizes; it is well defined even if $t_f^C=+\infty$, and $J_C=0$ whenever $\omega_C=1$. The lower and the upper values are $\underline{V}_C(\bX^0)=\sup_{\pi_C\in\Pi_C}\inf_{\pi_E\in\Pi_E}J_C(\bX^0;\pi_C,\pi_E)$ and $\overline{V}_C(\bX^0)=\inf_{\pi_E\in\Pi_E}\sup_{\pi_C\in\Pi_C}J_C(\bX^0;\pi_C,\pi_E)$. Writing $J_C(\pi_C,\pi_E)$ for $J_C(\bX^0;\pi_C,\pi_E)$, one has $\underline{V}_C\le\overline{V}_C$, since $\inf_{\pi_E}J_C(\pi_C',\pi_E)\le J_C(\pi_C',\pi_E')\le\sup_{\pi_C}J_C(\pi_C,\pi_E')$ for all $\pi_C'\in\Pi_C$ and $\pi_E'\in\Pi_E$. The subgame of $C$ has a value if $\underline{V}_C=\overline{V}_C$, which is then denoted by $V_C$.

Both games are governed by a single geometric object.

\begin{definition}[Dominance Region]\label{def:dominance}
Let $\|\bx_{P_i}-\bx_E\|>r_i$. The dominance potential and the dominance region of the evader against $P_i$ are
\begin{subequations}\label{eq:dominance}
\begin{align}
\varphi_i(\bz;\bX)&=\|\bz-\bx_{P_i}\|-r_i-\nu_i\|\bz-\bx_E\|,\label{eq:potential}\\
A_i(\bX)&=\big\{\bz\in\Rbb^d\;\big|\;\varphi_i(\bz;\bX)>0\big\},\label{eq:Ai}
\end{align}
\end{subequations}
and the dominance region against a coalition $C$ is
\begin{equation}\label{eq:DC}
\Dcal_C(\bX)=\bigcap_{i\in C}A_i(\bX),\qquad \Dcal_E(\bX)\triangleq\Dcal_{\Pcal}(\bX).
\end{equation}
\end{definition}

Dividing \eqref{eq:potential} by $v_i$ shows that
\begin{equation}\label{eq:timeadv}
\bz\in A_i(\bX)\iff\frac{\|\bz-\bx_E\|}{v_E}<\frac{\|\bz-\bx_{P_i}\|-r_i}{v_i},
\end{equation}
i.e., the evader reaches $\bz$ strictly before $P_i$ can approach $\bz$ within $r_i$, and $\Dcal_C(\bX)$ collects the points that the evader reaches before every member of $C$. The type of $A_i$ is decided by the speed ratio alone.

\begin{lemma}[Dominance Trichotomy]\label{lem:trichotomy}
Let $\bq_i=\bx_{P_i}-\bx_E$ with $q_i=\|\bq_i\|>r_i$. Then $\bx_E\in A_i(\bX)$, and the following statements hold.
\begin{propositionparts}
\item\label{part:tri-i} The dominance region $A_i(\bX)$ is bounded and strictly convex if $\nu_i>1$, unbounded and convex if $\nu_i=1$, and unbounded and nonconvex if $\nu_i<1$.
\item\label{part:tri-ii} If $\nu_i\ge1$, then $A_i(\bX)=\{\bz\mid H_i(\bz)>0\}$ and $\cl{A_i(\bX)}=\{\bz\mid\varphi_i(\bz;\bX)\ge0\}$, where
\begin{equation}\label{eq:Hi}
H_i(\bz)=\|\bz-\bx_{P_i}\|^2-\big(r_i+\nu_i\|\bz-\bx_E\|\big)^2
\end{equation}
is concave, and strictly concave if $\nu_i>1$.
\item\label{part:tri-iii} If $\nu_i\ge1$, then $A_i(\bX)=\{\bx_E+\varrho\be\mid\be\in\Sph,\ 0\le\varrho<\varrho_i(\be)\}$ with the radial function
\begin{equation}\label{eq:radial}
\varrho_i(\be)=\frac{q_i^2-r_i^2}{b_i(\be)+\sqrt{b_i(\be)^2+(\nu_i^2-1)(q_i^2-r_i^2)}},
\end{equation}
where $b_i(\be)=\nu_ir_i+\bq_i^{\top}\be$; moreover, $\varrho_i(\be)=+\infty$ if and only if $\nu_i=1$ and $b_i(\be)\le0$.
\item\label{part:tri-iv} If $\nu_i\ge1$, then, for every $\bz\in\partial A_i(\bX)$,
\begin{equation}\label{eq:gradphi}
\nabla\varphi_i(\bz;\bX)=\be_{P_i}(\bz)-\nu_i\be_E(\bz)\neq\mathbf{0},
\end{equation}
where $\be_{P_i}(\bz)=(\bz-\bx_{P_i})/\|\bz-\bx_{P_i}\|$ and $\be_E(\bz)=(\bz-\bx_E)/\|\bz-\bx_E\|$.
\end{propositionparts}
\end{lemma}

\begin{proof}
Since $\varphi_i(\bx_E;\bX)=q_i-r_i>0$, $\bx_E\in A_i(\bX)$. The parts are proved in the order \partref{part:tri-ii}, \partref{part:tri-iii}, \partref{part:tri-i}, \partref{part:tri-iv}.

\partref{part:tri-ii} Since $\|\bz-\bx_{P_i}\|\ge0$ and $r_i+\nu_i\|\bz-\bx_E\|\ge0$, squaring preserves the order of the two sides of \eqref{eq:potential}, so that $\varphi_i(\bz;\bX)>0$ if and only if $H_i(\bz)>0$, and $\varphi_i(\bz;\bX)\ge0$ if and only if $H_i(\bz)\ge0$. Expanding \eqref{eq:Hi} yields $H_i(\bz)=(1-\nu_i^2)\|\bz\|^2+2(\nu_i^2\bx_E-\bx_{P_i})^{\top}\bz+\|\bx_{P_i}\|^2-\nu_i^2\|\bx_E\|^2-r_i^2-2r_i\nu_i\|\bz-\bx_E\|$. Except for the last term, $H_i$ is a quadratic function with the Hessian $2(1-\nu_i^2)I$, which is negative semidefinite if $\nu_i\ge1$ and negative definite if $\nu_i>1$, and the last term is concave. Hence $H_i$ is concave, and strictly concave if $\nu_i>1$. Moreover, $H_i(\bx_E)=q_i^2-r_i^2>0$. If $H_i(\bz)\ge0$ and $\lambda\in(0,1]$, concavity gives $H_i((1-\lambda)\bz+\lambda\bx_E)\ge(1-\lambda)H_i(\bz)+\lambda H_i(\bx_E)>0$, and letting $\lambda\downarrow0$ shows $\{H_i\ge0\}\subseteq\cl{A_i(\bX)}$; the converse inclusion follows from continuity. Hence $\cl{A_i(\bX)}=\{H_i\ge0\}=\{\varphi_i\ge0\}$.

\partref{part:tri-iii} Write $\bz=\bx_E+\varrho\be$ with $\varrho\ge0$ and $\be\in\Sph$. Then $\|\bz-\bx_{P_i}\|^2=\varrho^2-2\varrho\bq_i^{\top}\be+q_i^2$, and \partref{part:tri-ii} shows that $\bz\in A_i(\bX)$ if and only if $\varrho^2-2\varrho\bq_i^{\top}\be+q_i^2>(r_i+\nu_i\varrho)^2$, i.e., $Q_{\be}(\varrho)<0$, where $b_i=b_i(\be)$ and $Q_{\be}(\varrho)\triangleq(\nu_i^2-1)\varrho^2+2b_i\varrho-(q_i^2-r_i^2)$, with $Q_{\be}(0)<0$. If $\nu_i>1$, $Q_{\be}$ is a convex quadratic whose roots have the negative product $-(q_i^2-r_i^2)/(\nu_i^2-1)$, so that $\{\varrho\ge0\mid Q_{\be}(\varrho)<0\}=[0,\varrho_+)$ with the positive root $\varrho_+=(\sqrt{b_i^2+(\nu_i^2-1)(q_i^2-r_i^2)}-b_i)/(\nu_i^2-1)$, which equals \eqref{eq:radial} after rationalizing the numerator. If $\nu_i=1$, $Q_{\be}(\varrho)=2b_i\varrho-(q_i^2-r_i^2)$ is affine, so that the same set is $[0,(q_i^2-r_i^2)/(2b_i))$ if $b_i>0$ and $[0,+\infty)$ if $b_i\le0$. Both cases are \eqref{eq:radial}, since $\sqrt{b_i^2}=|b_i|$ and $b_i+|b_i|=0$ for $b_i\le0$.

\partref{part:tri-i} Let $\nu_i>1$. The function \eqref{eq:radial} is finite and continuous on the compact set $\Sph$, so that $A_i(\bX)$ is bounded by \partref{part:tri-iii}. For distinct $\bz_1,\bz_2\in\cl{A_i(\bX)}$ and $\lambda\in(0,1)$, strict concavity gives $H_i(\lambda\bz_1+(1-\lambda)\bz_2)>\lambda H_i(\bz_1)+(1-\lambda)H_i(\bz_2)\ge0$, i.e., the open segment between any two points of $\cl{A_i(\bX)}$ lies in $A_i(\bX)$, and $A_i(\bX)$ is strictly convex.

Let $\nu_i=1$. Then $A_i(\bX)$ is convex by \partref{part:tri-ii}, and, for $\be=-\hat\bq_i$, $b_i(\be)=r_i-q_i<0$, so that $\varrho_i(\be)=+\infty$ and the ray $\{\bx_E-s\hat\bq_i\mid s\ge0\}$ lies in $A_i(\bX)$ by \partref{part:tri-iii}.

Let $\nu_i<1$, and let $B_i=\Rbb^d\setminus A_i(\bX)=\{\bz\mid\|\bz-\bx_{P_i}\|\le r_i+\nu_i\|\bz-\bx_E\|\}$. For $\bz\in B_i$, the triangle inequality $\|\bz-\bx_E\|\le\|\bz-\bx_{P_i}\|+q_i$ gives $(1-\nu_i)\|\bz-\bx_{P_i}\|\le r_i+\nu_iq_i$, so that $B_i$ is bounded, and $\bx_{P_i}\in B_i$. Hence $A_i(\bX)$ is unbounded. For every $\be\in\Sph$ and every sufficiently large $s>0$, the points $\bx_{P_i}\pm s\be$ lie outside the bounded set $B_i$, i.e., in $A_i(\bX)$, whereas their midpoint $\bx_{P_i}$ does not. Hence $A_i(\bX)$ is nonconvex.

\partref{part:tri-iv} By \partref{part:tri-ii}, $\partial A_i(\bX)=\{\varphi_i=0\}$, and $\varphi_i(\bx_E;\bX)>0>\varphi_i(\bx_{P_i};\bX)=-r_i-\nu_iq_i$, so that $\partial A_i(\bX)$ excludes $\bx_E$ and $\bx_{P_i}$; differentiating \eqref{eq:potential} gives \eqref{eq:gradphi}. If $\nabla\varphi_i(\bz;\bX)=\mathbf{0}$, taking norms yields $\nu_i=1$ and $\be_{P_i}(\bz)=\be_E(\bz)$, so that $\bx_{P_i}$ and $\bx_E$ lie on a common ray from $\bz$ and $\|\bz-\bx_{P_i}\|-\|\bz-\bx_E\|=\pm q_i$. Then $\varphi_i(\bz;\bX)=\pm q_i-r_i\neq0$, which contradicts $\bz\in\partial A_i(\bX)$. The proof is completed.
\end{proof}

The next lemma shows that, in the convex regime, the outcome of every coalition is decided by the dominance regions at the initial time.

\begin{lemma}[Static Characterization]\label{lem:static}
Let $C\subseteq\Pcal$ be a coalition with $\nu_i\ge1$ for all $i\in C$, and let Assumptions~\ref{ass:speed}--\ref{ass:initial} hold. Then the following statements hold.
\begin{propositionparts}
\item\label{part:st-i} The winning regions are complementary and given by
\begin{subequations}\label{eq:static}
\begin{align}
\Wcal_C^E&=\big\{\bX^0\;\big|\;\Dcal_C(\bX^0)\cap\Omega\neq\emptyset\big\},\label{eq:staticE}\\
\Wcal_C&=\big\{\bX^0\;\big|\;\Dcal_C(\bX^0)\cap\Omega=\emptyset\big\}.\label{eq:staticP}
\end{align}
\end{subequations}
\item\label{part:st-ii} The subgame of $C$ has the value
\begin{equation}\label{eq:valueC}
V_C(\bX^0)=\dist\big(\cl{\Dcal_C(\bX^0)},\Omega\big).
\end{equation}
\item\label{part:st-iii} Both \partref{part:st-i} and \partref{part:st-ii} are realized by decoupled strategies: the evader moves straight to a point of $\Dcal_C(\bX^0)$, and each $P_i$, $i\in C$, plays the exit-point strategy
\begin{equation}\label{eq:exit}
\bu_{P_i}(t)=\|\bu_E(t)\|\,\bd_i(t),
\end{equation}
where, with $\varrho_i$ of \eqref{eq:radial} evaluated at $\bX(t)$, $\bd_i(t)$ is the unit vector from $\bx_{P_i}(t)$ toward the exit point
\begin{equation}\label{eq:exitpoint}
\bvartheta_i(t)=\bx_E(t)+\varrho_i\big(\hat\bu_E(t)\big)\,\hat\bu_E(t)
\end{equation}
of the ray $\{\bx_E(t)+s\bu_E(t)\mid s\ge0\}$ from $\cl{A_i(\bX(t))}$ if $\varrho_i(\hat\bu_E(t))<+\infty$, and $\bd_i(t)=\hat\bu_E(t)$ otherwise ($\bu_{P_i}(t)=\mathbf{0}$ if $\bu_E(t)=\mathbf{0}$).
\end{propositionparts}
\end{lemma}

\begin{proof}
The proof shows that a straight path into $\Dcal_C$ is safe for the evader (Step~1), that the exit-point strategy makes the potential nonincreasing on the boundary (Step~2) and hence the dominance region nonexpanding (Step~3), and combines the three facts (Step~4).

\Step{Step 1 (Straight-line safety).} Let $i\in C$ and $\bz\in A_i(\bX^0)$, and let the evader move along $[\bx_E^0,\bz]$ at speed $v_E$, arriving at $t_{\bz}=\|\bz-\bx_E^0\|/v_E$. For $t\in[0,t_{\bz}]$, $\bw\triangleq\bx_E(t)$ lies in $[\bx_E^0,\bz]\subseteq A_i(\bX^0)$ by the convexity in \proppartref{lem:trichotomy}{part:tri-i}, and $\|\bw-\bx_E^0\|=v_Et$. For every motion of $P_i$ with $\|\dot\bx_{P_i}\|\le v_i$, one has $\|\bx_{P_i}(t)-\bx_E(t)\|\ge\|\bw-\bx_{P_i}^0\|-\|\bx_{P_i}(t)-\bx_{P_i}^0\|\ge\|\bw-\bx_{P_i}^0\|-v_it=\|\bw-\bx_{P_i}^0\|-\nu_i\|\bw-\bx_E^0\|=\varphi_i(\bw;\bX^0)+r_i>r_i$. Hence, if $\bz\in\Dcal_C(\bX^0)$, no member of $C$ captures the evader on $[0,t_{\bz}]$, whatever $\pi_C$ is.

\Step{Step 2 (Boundary rate).} Fix $i\in C$, let $P_i$ play \eqref{eq:exit}, and write $\varphi_i(\bz,t)=\varphi_i(\bz;\bX(t))$ and $A_i(t)=A_i(\bX(t))$ for $t<t_c^C$. For a fixed $\bz\notin\{\bx_{P_i}(t),\bx_E(t)\}$, differentiating \eqref{eq:potential} along \eqref{eq:dynamics} and \eqref{eq:exit} gives, for almost every $t$ and with the time argument omitted,
\begin{equation}\label{eq:rate}
\frac{\partial\varphi_i(\bz,t)}{\partial t}=v_i\|\bu_E\|\big(\be_E(\bz)^{\top}\hat\bu_E-\be_{P_i}(\bz)^{\top}\bd_i\big),
\end{equation}
which vanishes if $\bu_E=\mathbf{0}$. It is shown that
\begin{equation}\label{eq:boundaryrate}
\frac{\partial\varphi_i(\bz,t)}{\partial t}\le0,\qquad\forall\,\bz\in\partial A_i(t).
\end{equation}

\Step{Case (a): $\varrho_i(\hat\bu_E)<+\infty$.} Fix $\bz\in\partial A_i(t)$, let $\bvartheta_i$ be given by \eqref{eq:exitpoint}, and let $a=\|\bz-\bx_E\|$, $b=\|\bz-\bx_{P_i}\|$, $h=\|\bz-\bvartheta_i\|$, $s_E=\|\bvartheta_i-\bx_E\|$ and $s_P=\|\bvartheta_i-\bx_{P_i}\|$. Let $\eta$ and $\zeta$ be the angles at $\bx_E$ and $\bx_{P_i}$ in the triangles $(\bx_E,\bz,\bvartheta_i)$ and $(\bx_{P_i},\bz,\bvartheta_i)$, so that $\be_E(\bz)^{\top}\hat\bu_E=\cos\eta$ and $\be_{P_i}(\bz)^{\top}\bd_i=\cos\zeta$, and \eqref{eq:rate} reads
\begin{equation}\label{eq:ratecos}
\frac{\partial\varphi_i(\bz,t)}{\partial t}=v_i\|\bu_E\|(\cos\eta-\cos\zeta).
\end{equation}
Since $\bz,\bvartheta_i\in\partial A_i(t)$, \proppartref{lem:trichotomy}{part:tri-iv} gives $b,s_P>0$ and
\begin{equation}\label{eq:boundaryrel}
b=r_i+\nu_ia,\qquad s_P=r_i+\nu_is_E.
\end{equation}
The law of cosines in the two triangles, each of which spans a plane, gives $h^2=a^2+s_E^2-2as_E\cos\eta$ and $h^2=b^2+s_P^2-2bs_P\cos\zeta$. By \eqref{eq:boundaryrel}, $\nu_i\ge1$ and $r_i\ge0$, one has $b\ge a$ and $s_P\ge s_E$, so that $bs_P\ge as_E$. Subtracting the two expressions and using $\cos\eta\le1$, one obtains $2bs_P(\cos\zeta-\cos\eta)=b^2+s_P^2-a^2-s_E^2-2(bs_P-as_E)\cos\eta\ge b^2+s_P^2-a^2-s_E^2-2(bs_P-as_E)=(b-s_P)^2-(a-s_E)^2=(\nu_i^2-1)(a-s_E)^2\ge0$, where the last equality uses $b-s_P=\nu_i(a-s_E)$ from \eqref{eq:boundaryrel}. With \eqref{eq:ratecos}, this proves \eqref{eq:boundaryrate}.

\Step{Case (b): $\varrho_i(\hat\bu_E)=+\infty$.} By \proppartref{lem:trichotomy}{part:tri-iii}, $\nu_i=1$ and the ray $\{\bx_E+s\hat\bu_E\mid s\ge0\}$ lies in the closed convex set $\cl{A_i(t)}$, so that $\hat\bu_E\in0^+\cl{A_i(t)}$~\cite[Th.~8.3]{rockafellar1970convex}. Then \eqref{eq:exit} gives $\dot\bx_{P_i}=v_E\bu_E=\dot\bx_E$, and \eqref{eq:rate} and \eqref{eq:gradphi} give $\partial\varphi_i(\bz,t)/\partial t=-v_E(\be_{P_i}(\bz)-\be_E(\bz))^{\top}\bu_E=-v_E\nabla\varphi_i(\bz,t)^{\top}\bu_E$. For $\bz\in\partial A_i(t)$, $\bz+s\bu_E\in\cl{A_i(t)}$ for all $s\ge0$, i.e., $\varphi_i(\bz+s\bu_E,t)\ge0=\varphi_i(\bz,t)$ by \proppartref{lem:trichotomy}{part:tri-ii}, whence $\nabla\varphi_i(\bz,t)^{\top}\bu_E=\lim_{s\downarrow0}(\varphi_i(\bz+s\bu_E,t)-\varphi_i(\bz,t))/s\ge0$, and \eqref{eq:boundaryrate} holds again.

\Step{Step 3 (Non-expansion).} Fix $\bz$ and let $g(t)=\varphi_i(\bz,t)$. By the triangle inequality, $|\varphi_i(\bz;\bX')-\varphi_i(\bz;\bX)|\le\|\bx_{P_i}'-\bx_{P_i}\|+\nu_i\|\bx_E'-\bx_E\|$, so that $g$ is Lipschitz with the constant $2v_i$ and $g'(t)=\partial\varphi_i(\bz,t)/\partial t$ for almost every $t$. Suppose that $g(t_1)\le0<g(t')$ for some $t_1<t'<t_c^C$, and let $s=\sup\{t\in[t_1,t']\mid g(t)\le0\}$, so that $g(s)=0$, i.e., $\bz\in\partial A_i(s)$, and $g>0$ on $(s,t']$. By \proppartref{lem:trichotomy}{part:tri-iv} and continuity, there exist $\rho_0,m,K,\tau>0$ such that, for $t\in[s,s+\tau]$, the ball $\bz+\rho_0\Ball$ excludes $\bx_{P_i}(t)$ and $\bx_E(t)$, $\|\nabla\varphi_i(\cdot,t)\|\ge m$ on it, and, by \eqref{eq:rate}, $\partial\varphi_i(\cdot,t)/\partial t$ is $K$-Lipschitz on it. If $0<g(t)<m\rho_0$, the normalized gradient flow of $-\varphi_i(\cdot,t)$ from $\bz$ decreases $\varphi_i(\cdot,t)$ at a rate of at least $m$ and reaches a point $\bz_b\in\partial A_i(t)$ with $\|\bz-\bz_b\|\le g(t)/m$. Then \eqref{eq:boundaryrate} yields $g'(t)\le\partial\varphi_i(\bz_b,t)/\partial t+K\|\bz-\bz_b\|\le(K/m)\,g(t)$, so that $\frac{\mathrm{d}}{\mathrm{d}t}\big(e^{-Kt/m}g(t)\big)\le0$ on a right neighborhood of $s$, and $g(s)=0$ gives $g\le0$ there, a contradiction. Hence $g(t_1)\le0$ implies $g(t_2)\le0$ for $t_1\le t_2<t_c^C$, i.e.,
\begin{equation}\label{eq:nested}
A_i(t_2)\subseteq A_i(t_1),\qquad 0\le t_1\le t_2<t_c^C.
\end{equation}

\Step{Step 4 (Conclusion).} \partref{part:st-i} If $\Dcal_C(\bX^0)\cap\Omega\neq\emptyset$, let the evader move straight to a point $\bz$ of this set. By Step~1, $t_c^C>t_{\bz}$ for every $\pi_C\in\Pi_C$, and $t_\Omega\le t_{\bz}$ since $\bz\in\Omega$; hence $\omega_C=1$ and $\bX^0\in\Wcal_C^E$. If $\Dcal_C(\bX^0)\cap\Omega=\emptyset$, let every $P_i$, $i\in C$, play \eqref{eq:exit}. Before capture, $\varphi_i(\bx_E(t),t)=\|\bx_{P_i}(t)-\bx_E(t)\|-r_i>0$, i.e., $\bx_E(t)\in A_i(t)$ for every $i\in C$, and \eqref{eq:nested} gives, for all $t<t_c^C$,
\begin{equation}\label{eq:trap}
\bx_E(t)\in\bigcap_{i\in C}A_i(t)\subseteq\bigcap_{i\in C}A_i(0)=\Dcal_C(\bX^0)\subseteq\Omega_{\rm play}.
\end{equation}
Hence $t_\Omega\ge t_c^C$, $\omega_C=0$ for every $\pi_E$, and $\bX^0\in\Wcal_C$. The two cases are exhaustive, which proves \eqref{eq:static}.

\partref{part:st-ii} Let $V=\dist(\cl{\Dcal_C(\bX^0)},\Omega)$. For every $\epsilon>0$ there is $\bz_\epsilon\in\Dcal_C(\bX^0)$ with $\dist(\bz_\epsilon,\Omega)\le V+\epsilon$. Let the evader move straight to $\bz_\epsilon$. By Step~1, $t_c^C>t_{\bz_\epsilon}$ for every $\pi_C$; either $t_\Omega\le t_{\bz_\epsilon}$ and $J_C=0$, or $t_f^C\ge t_{\bz_\epsilon}$ and $J_C\le\dist(\bz_\epsilon,\Omega)\le V+\epsilon$. Hence $\overline{V}_C\le V$. Conversely, let every $P_i$, $i\in C$, play \eqref{eq:exit}. By \eqref{eq:trap} and continuity, $\bx_E(t)\in\cl{\Dcal_C(\bX^0)}$ for all $t\in[0,t_f^C]$, so that $J_C\ge V$ for every $\pi_E$, and $\underline{V}_C\ge V$. Since $\underline{V}_C\le\overline{V}_C$, \eqref{eq:valueC} follows.

\partref{part:st-iii} The strategies used above are those of \partref{part:st-iii}. The right-hand side of \eqref{eq:exit} depends only on $\Info_P(t)$ in \eqref{eq:infoP}, is continuous in $\bu_E(t)$ and is locally Lipschitz in $\bX(t)$, so that \eqref{eq:exit} generates a unique absolutely continuous trajectory up to capture for every $\bu_E\in\Pi_E$ and is a non-anticipative strategy. The proof is completed.
\end{proof}

\autoref{lem:static} extends the non-expansion of the dominance regions in~\cite[Th.~1]{ma2026cooperative}, \cite{huang2026value} and~\cite{dorothy2024one} and the geometric values in~\cite{lee2024solutions} from pursuers faster than the evader to all $\nu_i\ge1$; for $\nu_i=1$, the dominance region is unbounded, and Case~(b) of Step~2, in which the evader runs along a recession direction, has no counterpart for faster pursuers. Moreover, the straight-line strategy of the evader is open-loop and defeats every motion of the pursuers, and \eqref{eq:exit} depends only on the past and the current control of the evader; hence \eqref{eq:valueC} is the value in the sense of Elliott and Kalton~\cite{elliott1972existence,evans1984differential,bardi1997optimal} for non-anticipative strategies of the pursuers against measurable controls of the evader. Three features of \autoref{lem:static} are used below. First, the members of a coalition act independently, so that their cooperation is encoded in the intersection \eqref{eq:DC}. Second, the outcome of every coalition depends on the state only through the family
\begin{equation}\label{eq:family}
\Fcal(\bX)=\big\{\Omega,\ A_1(\bX),\ \dots,\ A_N(\bX)\big\}.
\end{equation}
Third, \eqref{eq:static} is exact. The second feature suggests recording which subfamilies of \eqref{eq:family} have a common point.

\begin{definition}[Dominance Nerve]\label{def:nerve}
Index the target region by $0$ and let $F_0=\Omega$ and $F_i=A_i(\bX)$ for $i\in\Pcal$. The dominance nerve at $\bX$ is the abstract simplicial complex
\begin{equation}\label{eq:nerve}
\Ncal(\bX)=\Big\{\sigma\subseteq\{0\}\cup\Pcal\;\Big|\;\bigcap_{i\in\sigma}F_i\neq\emptyset\Big\}.
\end{equation}
A subset of $\{0\}\cup\Pcal$ that is not in $\Ncal(\bX)$ is a non-face, and a non-face all of whose proper subsets are faces is a minimal non-face.
\end{definition}

The nerve of a family of sets is a classical object of combinatorial topology and the standard tool of topological Helly theorems~\cite{kalai2008leray}; \eqref{eq:nerve} is closed under taking subsets. Its structure in the convex regime is as follows.

\begin{proposition}[Nerve Characterization]\label{prop:nerve}
Let $\nu_i\ge1$ for all $i\in\Pcal$, and let Assumptions~\ref{ass:speed}--\ref{ass:initial} hold. Then, for every state $\bX$ satisfying \autoref{ass:initial}, the following statements hold.
\begin{propositionparts}
\item\label{part:nv-i} Every set of pursuers is a face, i.e., $2^{\Pcal}\subseteq\Ncal(\bX)$; hence every non-face contains $0$.
\item\label{part:nv-ii} For every coalition $C$, $\bX\in\Wcal_C$ if and only if $C\cup\{0\}\notin\Ncal(\bX)$.
\item\label{part:nv-iii} A coalition $C$ wins and every proper subcoalition of $C$ loses if and only if $C\cup\{0\}$ is a minimal non-face of $\Ncal(\bX)$.
\end{propositionparts}
\end{proposition}

\begin{proof}
\partref{part:nv-i} By \autoref{lem:trichotomy}, $\bx_E\in\bigcap_{i\in C}A_i(\bX)$ for every $C\subseteq\Pcal$. \partref{part:nv-ii} This is \eqref{eq:staticP}. \partref{part:nv-iii} The proper subsets of $C\cup\{0\}$ are the subsets of $C$, faces by \partref{part:nv-i}, and $C'\cup\{0\}$ with $C'\subsetneq C$, which are faces exactly when $C'$ loses by \partref{part:nv-ii}. The proof is completed.
\end{proof}

The following definition does not presuppose \autoref{prop:nerve}, so that it also applies to \autoref{sec:beyond}. A game $\Gcal$ is specified by the data $(d,\Pcal,\{v_i,r_i\}_{i\in\Pcal},v_E,\Omega)$ satisfying Assumptions~\ref{ass:speed} and~\ref{ass:target}, and a class $\Gfrak$ is a set of games.

\begin{definition}[Coalition Number and Helly Number]\label{def:helly}
For a game $\Gcal$ and a state $\bX\in\Wcal_{\Pcal}$ satisfying \autoref{ass:initial}, from which the whole team wins, the coalition number is
\begin{subequations}\label{eq:helly}
\begin{align}
\kappa(\Gcal,\bX)&=\min\big\{|C|\;\big|\;C\subseteq\Pcal,\ \bX\in\Wcal_C\big\},\label{eq:kappaX}\\
\intertext{and the coalition number and the Helly number of a class $\Gfrak$ are}
\kappa(\Gfrak)&=\sup_{\Gcal\in\Gfrak}\ \sup_{\bX\in\Wcal_{\Pcal}}\ \kappa(\Gcal,\bX),\label{eq:kappaG}\\
h(\Gfrak)&=\kappa(\Gfrak)+1,\label{eq:hG}
\end{align}
\end{subequations}
where $\bX$ ranges over the states of $\Wcal_{\Pcal}$ satisfying \autoref{ass:initial}, and $\kappa(\Gfrak)=h(\Gfrak)=+\infty$ if the supremum is infinite.
\end{definition}

Equivalently, $h(\Gfrak)$ is the least integer $h$ such that, in every game of $\Gfrak$ and at every state from which the whole team wins, some coalition of at most $h-1$ pursuers already wins. A coalition of the smallest size \eqref{eq:kappaX} is minimal with respect to inclusion. By \autoref{prop:nerve}, if $\nu_i\ge1$ for all $i\in\Pcal$, then $\kappa(\Gcal,\bX)+1$ is the smallest cardinality of a non-face of $\Ncal(\bX)$, i.e., of a subfamily of \eqref{eq:family} without a common point. Bounds on this cardinality are what Helly-type theorems provide~\cite{helly1923mengen,eckhoff1993helly}, which explains the name of $h(\Gfrak)$. The family \eqref{eq:family} consists of convex sets under the following three hypotheses:
\begin{enumerate}
\setlength{\itemindent}{0.6em}
\hypitem{Speed}: $\nu_i\ge1$ for all $i\in\Pcal$;\label{hyp:speed}
\hypitem{Target}: $\Omega$ is convex;\label{hyp:target}
\hypitem{Space}: the players move in $\Rbb^d$ without obstacles, as in \eqref{eq:dynamics}.\label{hyp:space}
\end{enumerate}
\hypref{hyp:speed} makes every $A_i$ convex by \proppartref{lem:trichotomy}{part:tri-i}, \hypref{hyp:target} makes $\Omega$ convex, and \hypref{hyp:space} keeps the Euclidean distance in \eqref{eq:potential}. The class of all games in $\Rbb^d$ that satisfy \hypref{hyp:speed}--\hypref{hyp:space} is denoted by $\Gfrak_d$. This paper solves the following two problems.

\begin{problem}[Helly Number]\label{prob:helly}
For $\Gfrak_d$ and for the classes obtained by dropping one of \hypref{hyp:speed}--\hypref{hyp:space}, determine or bound the Helly number, and construct the strategies with which a coalition of at most $h-1$ pursuers wins whenever the whole team does.
\end{problem}

\begin{problem}[Consequences]\label{prob:consequences}
For a class with a finite Helly number, characterize the value $V_{\Pcal}$ and the assignment of pursuers to several evaders through the coalitions of at most $h-1$ pursuers.
\end{problem}

\begin{remark}[Carath\'eodory and Helly]\label{rem:caratheodory}
Without a target region, with equal speeds and with point capture, Pshenichnyi~\cite{pshenichnyi1976simple} showed that the pursuers capture the evader if and only if $\bx_E^0\in\interior\conv\{\bx_{P_i}^0\}_{i\in\Pcal}$. By the theorem of Steinitz~\cite{eckhoff1993helly}, a point in the interior of the convex hull of a finite set lies in the interior of the convex hull of at most $2d$ of its points, so that at most $2d$ pursuers are needed for capture. The target region replaces the convex hull by the intersection \eqref{eq:DC}, and Steinitz's theorem by Helly's: the numbers $d$ here and $2d$ for~\cite{pshenichnyi1976simple} stem from the two dual families of combinatorial convexity, the theorems of Helly type and those of Carath\'eodory type~\cite{eckhoff1993helly}.
\end{remark}

\begin{remark}[Classical Cases]\label{rem:classical}
The region \eqref{eq:Ai} unifies the planar dominance regions of the literature. If $r_i=0$, $\partial A_i$ is an Apollonius circle for $\nu_i>1$~\cite{isaacs1965differential} and the bisector of $\bx_E$ and $\bx_{P_i}$ for $\nu_i=1$, and, if $\nu_i=1$ and $r_i=0$ for all $i\in\Pcal$, $\Dcal_E$ is the Voronoi cell of the evader~\cite{zhou2016cooperative}. If $r_i>0$, $\partial A_i$ is a Cartesian oval for $\nu_i>1$~\cite{lee2024solutions,huang2026value,yan2026pursuit} and a hyperbola branch for $\nu_i=1$~\cite{li2026geometric}.
\end{remark}

The dominance regions \eqref{eq:dominance}, the dominance nerve \eqref{eq:nerve} and the Helly number \eqref{eq:helly} constitute the HeRA framework. \autoref{sec:convex} determines $h(\Gfrak_d)$ and derives the consequences of \autoref{prob:consequences}, and \autoref{sec:beyond} drops \hypref{hyp:speed}, \hypref{hyp:target} and \hypref{hyp:space} in turn.

\section{Helly Numbers Under Convexity}\label{sec:convex}

This section solves \autoref{prob:helly} for the class $\Gfrak_d$ and \autoref{prob:consequences} for the games in it. Under \hypref{hyp:speed}--\hypref{hyp:space}, every member of the family \eqref{eq:family} is convex by \proppartref{lem:trichotomy}{part:tri-i}, and the dominance regions share the point $\bx_E$. The combinatorics of such families is governed by the following form of Helly's theorem, in which one member is distinguished.

\begin{lemma}[Anchored Helly Theorem]\label{lem:helly}
Let $K_0,K_1,\dots,K_N\subseteq\Rbb^d$ be convex, $K_0\neq\emptyset$ and $\bigcap_{i=1}^{N}K_i\neq\emptyset$. If $\bigcap_{i=0}^{N}K_i=\emptyset$, then there exists $I\subseteq\{1,\dots,N\}$ with $1\le|I|\le d$ such that $K_0\cap\bigcap_{i\in I}K_i=\emptyset$.
\end{lemma}

\begin{proof}
By Helly's theorem~\cite{helly1923mengen}, a finite family of convex sets in $\Rbb^d$ without a common point contains a subfamily of at most $d+1$ members without a common point. Every subfamily of $\{K_1,\dots,K_N\}$ contains a point of $\bigcap_{i=1}^{N}K_i$, so that the subfamily contains $K_0$ and has the form $\{K_0\}\cup\{K_i\}_{i\in I}$ with $|I|\le d$, and $I\neq\emptyset$ because $K_0\neq\emptyset$. The proof is completed.
\end{proof}

The first main result determines the Helly number of $\Gfrak_d$.

\begin{theorem}[Helly Bound]\label{thm:helly}
Let $\Gcal\in\Gfrak_d$. Then, on the states satisfying \autoref{ass:initial}, the following statements hold.
\begin{propositionparts}
\item\label{part:hb-i} \textit{Minimal coalitions.} For every $\bX\in\Wcal_{\Pcal}$, every inclusion-minimal winning coalition has at most $d$ members; equivalently, every minimal non-face of $\Ncal(\bX)$ has at most $d+1$ vertices.
\item\label{part:hb-ii} \textit{Decomposition.} The winning region of the team satisfies
\begin{equation}\label{eq:decompP}
\Wcal_{\Pcal}=\bigcup_{C\subseteq\Pcal,\ |C|\le d}\Wcal_C,
\end{equation}
and that of the evader is the intersection of the regions $\Wcal_C^E$ over the same coalitions.
\item\label{part:hb-iii} \textit{Tightness.} For every $\nu\ge1$, there exist a game $\Gcal\in\Gfrak_d$ with $N=d$, $\nu_i=\nu$ and $r_i=0$ for all $i\in\Pcal$, and a state $\bX^0\in\Wcal_{\Pcal}$ with $\kappa(\Gcal,\bX^0)=d$.
\end{propositionparts}
Consequently, $\kappa(\Gfrak_d)=d$ and $h(\Gfrak_d)=d+1$.
\end{theorem}

\begin{proof}
\partref{part:hb-i} Let $C$ be an inclusion-minimal winning coalition at $\bX$. By \eqref{eq:staticP}, $\Omega\cap\bigcap_{i\in C}A_i(\bX)=\emptyset$, where $\Omega$ and every $A_i(\bX)$ are convex by \hypref{hyp:target} and \proppartref{lem:trichotomy}{part:tri-i}, and $\bx_E\in\bigcap_{i\in C}A_i(\bX)$ by \autoref{lem:trichotomy}. \autoref{lem:helly} with $K_0=\Omega$ yields $C'\subseteq C$ with $|C'|\le d$ and $\Dcal_{C'}(\bX)\cap\Omega=\emptyset$, i.e., $\bX\in\Wcal_{C'}$ by \eqref{eq:staticP}, and minimality gives $C'=C$. The statement on the nerve is equivalent by \proppartref{prop:nerve}{part:nv-iii}.

\partref{part:hb-ii} The inclusion $\supseteq$ in \eqref{eq:decompP} is \eqref{eq:monotone}. Conversely, if $\bX\in\Wcal_{\Pcal}$, the finite family of coalitions winning at $\bX$ has an inclusion-minimal member $C$, and $|C|\le d$ by \partref{part:hb-i}. By \proppartref{lem:static}{part:st-i}, $\Wcal_C^E$ is the complement $(\Wcal_C)^{\mathrm c}$ of $\Wcal_C$ in the state space for every $C$, and De~Morgan's laws turn \eqref{eq:decompP} into $\Wcal_{\Pcal}^E=(\Wcal_{\Pcal})^{\mathrm c}=(\bigcup_{|C|\le d}\Wcal_C)^{\mathrm c}=\bigcap_{|C|\le d}(\Wcal_C)^{\mathrm c}=\bigcap_{|C|\le d}\Wcal_C^E$.

\partref{part:hb-iii} The construction is given in three steps.

\Step{Step 1 (Configuration).} Let $s>0$, $\bx_E^0=\mathbf{0}$ and $\bx_{P_i}^0=s\bar\be_i$ for $i\in\Pcal=\{1,\dots,d\}$. With $r_i=0$, expanding \eqref{eq:potential} gives, for $\nu>1$ and $\beta\triangleq s/(\nu^2-1)$, $\|\bz-s\bar\be_i\|^2-\nu^2\|\bz\|^2=-(\nu^2-1)\|\bz\|^2-2s\bar\be_i^{\top}\bz+s^2=-(\nu^2-1)(\|\bz+\beta\bar\be_i\|^2-\nu^2\beta^2)$, and, for $\nu=1$, $\|\bz-s\bar\be_i\|^2-\|\bz\|^2=s^2-2s\bar\be_i^{\top}\bz$. Hence $A_i(\bX^0)$ is the ball $\{\bz\mid\|\bz+\beta\bar\be_i\|<\nu\beta\}$ if $\nu>1$ and the half-space $\{\bz\mid\bar\be_i^{\top}\bz<s/2\}$ if $\nu=1$.

\Step{Step 2 (Support values).} For $C\subseteq\Pcal$, let $m(C)=\sup\{\bone^{\top}\bz\mid\bz\in\Dcal_C(\bX^0)\}$. It is shown that
\begin{equation}\label{eq:supportgap}
m(\Pcal)<m(\Pcal\setminus\{j\}),\qquad\forall\,j\in\Pcal.
\end{equation}
If $\nu=1$, then $m(\Pcal)=ds/2$, whereas $t\bar\be_j\in\Dcal_{\Pcal\setminus\{j\}}(\bX^0)$ for all $t\ge0$, so that $m(\Pcal\setminus\{j\})=+\infty$. Let $\nu>1$. The set $F=\cl{\Dcal_{\Pcal}(\bX^0)}$ is an intersection of closed balls, hence compact and strictly convex, and $\bone^{\top}\bz$ attains its maximum over $F$ at a unique point $\bz^*$. A permutation of the coordinates maps $F$ onto itself and fixes $\bone$, so that $\bz^*=t^*\bone$ for some $t^*$. On the line $\{t\bone\}$, every constraint of $F$ reads $(t+\beta)^2+(d-1)t^2\le\nu^2\beta^2$, i.e., $dt^2+2\beta t-(\nu^2-1)\beta^2\le0$, whence $t^*=(\beta/d)(\sqrt{1+d(\nu^2-1)}-1)>0$ and $m(\Pcal)=dt^*$, and all $d$ constraints are active at $\bz^*$. Since $\mathbf{0}\in\interior F$ is a Slater point, the Karush--Kuhn--Tucker (KKT) conditions~\cite[Th.~28.3]{rockafellar1970convex} give $\bone=M\boldsymbol{\lambda}$ with $\boldsymbol{\lambda}\ge\mathbf{0}$ and $M=[\bz^*+\beta\bar\be_1,\dots,\bz^*+\beta\bar\be_d]=t^*\bone\bone^{\top}+\beta I$. By the matrix determinant lemma and the Sherman--Morrison formula, $\det M=\beta^{d-1}(\beta+dt^*)>0$ and $M^{-1}=\beta^{-1}\big(I-t^*(\beta+dt^*)^{-1}\bone\bone^{\top}\big)$, so that the multiplier vector is unique and positive,
\begin{equation}\label{eq:tightlambda}
\boldsymbol{\lambda}=M^{-1}\bone=\frac{1}{\beta+dt^*}\,\bone.
\end{equation}
If $m(\Pcal\setminus\{j\})=m(\Pcal)$, then $\bz^*\in F\subseteq\cl{\Dcal_{\Pcal\setminus\{j\}}(\bX^0)}$ also maximizes $\bone^{\top}\bz$ over $\cl{\Dcal_{\Pcal\setminus\{j\}}(\bX^0)}$, and the KKT conditions of this problem give $\bone=M\boldsymbol{\mu}$ with $\boldsymbol{\mu}\ge\mathbf{0}$ and $\mu_j=0$, which contradicts \eqref{eq:tightlambda}. Hence \eqref{eq:supportgap} holds.

\Step{Step 3 (Target).} Fix $\tau$ with $m(\Pcal)<\tau<\min_jm(\Pcal\setminus\{j\})$, pick $\bw_j\in\Dcal_{\Pcal\setminus\{j\}}(\bX^0)$ with $\bone^{\top}\bw_j>\tau$, let $\rho>\max_j\|\bw_j\|$, and let $\Omega=\{\bz\in\Rbb^d\mid\bone^{\top}\bz\ge\tau,\ \|\bz\|\le\rho\}$, which is compact and convex. Since $\tau>m(\Pcal)>0$, $\bx_E^0\notin\Omega$, and Assumptions~\ref{ass:speed}--\ref{ass:initial} and \hypref{hyp:speed}--\hypref{hyp:space} hold. Every $\bz\in\Dcal_{\Pcal}(\bX^0)$ satisfies $\bone^{\top}\bz\le m(\Pcal)<\tau$, so $\Dcal_{\Pcal}(\bX^0)\cap\Omega=\emptyset$ and $\bX^0\in\Wcal_{\Pcal}$. Every $C$ with $|C|\le d-1$ is contained in some $\Pcal\setminus\{j\}$, so $\bw_j\in\Dcal_C(\bX^0)\cap\Omega$ and $\bX^0\notin\Wcal_C$. Hence $\kappa(\Gcal,\bX^0)=d$ and, with \partref{part:hb-i}, $\kappa(\Gfrak_d)=d$. The proof is completed.
\end{proof}

\begin{remark}[Global Versus Local]\label{rem:global}
\autoref{thm:helly} identifies $d+1$, the Helly number of convex sets in $\Rbb^d$~\cite{eckhoff1993helly}, as the Helly number of $\Gfrak_d$, and \partref{part:hb-iii} shows that no speed ratio $\nu\ge1$ lowers it. The bound differs from the local active sets of~\cite{liu2026coordinated} and~\cite[Cor.~1]{ma2026cooperative}, obtained at the closest point from tangent planes and from Carath\'eodory's theorem for cones, in two respects. First, it holds at every state of $\Wcal_{\Pcal}$, including the states on the barrier, at which $\cl{\Dcal_{\Pcal}}$ touches $\Omega$, $V_{\Pcal}=0$ and the direction $\bx^*-\by^*$ used there vanishes. Second, it produces a coalition that wins alone, with the decoupled strategies of \proppartref{lem:static}{part:st-iii}, rather than a set of active constraints of the whole team. The two viewpoints are reconciled in \autoref{thm:envelope}\partref{part:ve-ii}.
\end{remark}

\begin{figure}[!t]
\centerline{\includegraphics[width=0.88\columnwidth]{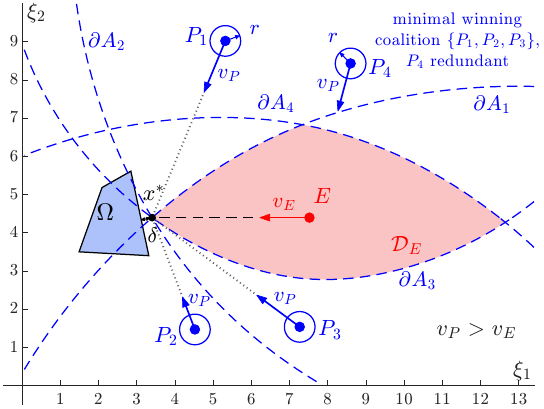}}
\caption{\autoref{ex:spatial}: section of a reach--avoid game in $\Rbb^3$ ($v_i=1.5$, $v_E=1.3$, $r_i=0.4$) by the plane $\Pi$ through $E$, $\bx^*$ and its closest point in $\Omega$, with Cartesian coordinates $(\xi_1,\xi_2)$ in $\Pi$; line styles are those of Fig.~\ref{fig:model}. The tetrahedron $\Omega$, the boundaries $\partial A_i$ and $\Dcal_E$ are cut by $\Pi$, and the pursuers, at the distances $1.21$, $4.09$, $1.85$ and $2.49$ from $\Pi$, are projected onto it with their capture balls. The boundaries of $P_1$, $P_2$ and $P_3$ all pass through $\bx^*$, at the distance $\delta=0.291$ from $\Omega$, whereas $\partial A_4$ does not.}
\label{fig:helly3d}
\end{figure}

\begin{example}[Spatial Coalitions]\label{ex:spatial}
Let $d=3$, $v_i=1.5$, $v_E=1.3$ and $r_i=0.4$, let $\Omega$ be the tetrahedron with the vertices $(3.1,4.3,6.8)$, $(3.3,2.7,2.6)$, $(3.0,6.5,5.3)$ and $(0.3,4.1,4.6)$, and let $\bx_E=(7.4,5.6,4.7)$, $\bx_{P_1}=(6.2,3.8,9.5)$, $\bx_{P_2}=(4.1,3.2,0.5)$, $\bx_{P_3}=(6.4,8.6,3.4)$ and $\bx_{P_4}=(9.5,1.6,6.5)$. The outcomes of all $15$ coalitions are decided by \eqref{eq:static}, with the distances computed by convex programming. For every coalition $C$ of at most two pursuers, $\Omega$ contains a point $\bz$ with $\min_{i\in C}\varphi_i(\bz;\bX)\ge0.275$, so that $C$ loses by \eqref{eq:timeadv}. The coalition $\{P_1,P_2,P_3\}$ wins with the safe distance $\delta=\|\bx^*-\by^*\|=0.291$, and $P_4$ is redundant. Fig.~\ref{fig:helly3d} shows why a third pursuer is needed: within the plane $\Pi$ of the figure, the pairs $\{P_1,P_2\}$ and $\{P_1,P_3\}$ already keep $E$ away from $\Omega$, but the points of $\Omega$ that $E$ reaches ahead of them lie outside $\Pi$. Hence $\kappa(\Gcal,\bX)=3=d$: the bound of \autoref{thm:helly}\partref{part:hb-i} is attained by a configuration without the symmetry of \partref{part:hb-iii}, with positive capture radii and a polyhedral target.
\end{example}

The characterization of the bases requires the uniqueness of the closest points, which holds under the following mild condition.

\begin{assumption}[Regularity]\label{ass:regular}
The target region $\Omega$ is compact, and $r_i>0$ for every $i\in\Pcal$ with $\nu_i=1$.
\end{assumption}

\autoref{ass:regular} excludes only unbounded targets and the equal-speed point capture, in which $A_i$ is a half-space (\autoref{rem:classical}); it is not used in \autoref{thm:helly}.

\begin{lemma}[Critical Pair]\label{lem:critical}
Let $\Gcal\in\Gfrak_d$ satisfy \autoref{ass:regular}, let $\bX$ be a state and $C\subseteq\Pcal$ a nonempty coalition. Then the following statements hold.
\begin{propositionparts}
\item\label{part:cp-i} For every $i\in\Pcal$, $\partial A_i(\bX)$ contains no segment of positive length.
\item\label{part:cp-ii} If $V_C(\bX)>0$, there exists a unique pair $(\bx_C,\by_C)\in\cl{\Dcal_C(\bX)}\times\Omega$ with $\|\bx_C-\by_C\|=V_C(\bX)$, called the critical pair of $C$, and $\bx_C\in\partial\Dcal_C(\bX)$.
\item\label{part:cp-iii} A pair $(\bx,\by)\in\cl{\Dcal_C(\bX)}\times\Omega$ with $\bx\neq\by$ minimizes $\|\bx-\by\|$ over $\cl{\Dcal_C(\bX)}\times\Omega$ if and only if, with the active set $C(\bx)=\{i\in C\mid\varphi_i(\bx;\bX)=0\}$,
\begin{subequations}\label{eq:optimality}
\begin{align}
\bx-\by&\in\cone\{\nabla\varphi_i(\bx;\bX)\}_{i\in C(\bx)},\label{eq:optD}\\
\bx-\by&\in N_{\Omega}(\by).\label{eq:optOmega}
\end{align}
\end{subequations}
\end{propositionparts}
\end{lemma}

\begin{proof}
\partref{part:cp-i} Suppose that $[\bz_1,\bz_2]\subseteq\partial A_i(\bX)$ with $\bz_1\neq\bz_2$, so that $H_i=0$ on $[\bz_1,\bz_2]$ by \proppartref{lem:trichotomy}{part:tri-ii}. If $\nu_i>1$, strict concavity gives $H_i\big(\frac{\bz_1+\bz_2}{2}\big)>0$, a contradiction. If $\nu_i=1$, then $r_i>0$ by \autoref{ass:regular}, and the expansion of \eqref{eq:Hi} in the proof of \autoref{lem:trichotomy} reduces to $H_i(\bz)=\ell_i(\bz)-2r_i\|\bz-\bx_E\|$ with the affine function $\ell_i(\bz)=2(\bx_E-\bx_{P_i})^{\top}\bz+\|\bx_{P_i}\|^2-\|\bx_E\|^2-r_i^2$. Hence $\|\bz-\bx_E\|=\ell_i(\bz)/(2r_i)$ is affine on $[\bz_1,\bz_2]$, and, with $\bmid=(\bz_1+\bz_2)/2$, $\|(\bz_1-\bx_E)+(\bz_2-\bx_E)\|=2\|\bmid-\bx_E\|=\|\bz_1-\bx_E\|+\|\bz_2-\bx_E\|$. Since $\bx_E\notin\partial A_i(\bX)$, equality in the triangle inequality forces $\bz_1$ and $\bz_2$ onto a common ray from $\bx_E$. By \proppartref{lem:trichotomy}{part:tri-iii}, such a ray meets $\partial A_i(\bX)$ at most once, namely at the distance $\varrho_i(\be)$, a contradiction.

\partref{part:cp-ii} Since $\Omega$ is compact and $\cl{\Dcal_C(\bX)}$ is closed, a minimizing sequence has a convergent subsequence, and a closest pair exists. Let $(\bx_1,\by_1)$ and $(\bx_2,\by_2)$ be closest pairs. Their differences are elements of minimum norm of the closed convex set $\cl{\Dcal_C(\bX)}-\Omega$, which is unique; hence $\bx_1-\by_1=\bx_2-\by_2\triangleq\bw$ with $\|\bw\|=V_C>0$, and every convex combination $(\bx_\lambda,\by_\lambda)$ of the two pairs is a closest pair. If $\bx_\lambda$ belonged to the open set $\Dcal_C(\bX)$, then $\bx_\lambda-\epsilon\bw\in\Dcal_C(\bX)$ and $\|\bx_\lambda-\epsilon\bw-\by_\lambda\|=(1-\epsilon)V_C$ for a small $\epsilon>0$, which is impossible. Hence $[\bx_1,\bx_2]\subseteq\partial\Dcal_C(\bX)$. Suppose $\bx_1\neq\bx_2$, and let $\bmid$ be the midpoint. Since $\cl{\Dcal_C(\bX)}=\bigcap_{i\in C}\cl{A_i(\bX)}$~\cite[Th.~6.5]{rockafellar1970convex} and $\bmid\notin\bigcap_{i\in C}A_i(\bX)$, some $i\in C$ has $\varphi_i(\bmid;\bX)=0$, i.e., $H_i(\bmid)=0$. For $\bz\in[\bx_1,\bx_2]$, write $\bmid=\theta\bz+(1-\theta)\bz'$ with $\bz'$ an endpoint and $\theta\in(0,1]$; concavity and $H_i\ge0$ on $[\bx_1,\bx_2]$ give $0=H_i(\bmid)\ge\theta H_i(\bz)+(1-\theta)H_i(\bz')\ge\theta H_i(\bz)\ge0$, so that $[\bx_1,\bx_2]\subseteq\partial A_i(\bX)$, which contradicts \partref{part:cp-i}. Hence the closest pair is unique, and $\bx_C\in\partial\Dcal_C(\bX)$ was shown above.

\partref{part:cp-iii} The function $(\bx,\by)\mapsto\|\bx-\by\|$ is convex and, for $\bx\neq\by$, differentiable with the gradient $(\bu,-\bu)$, $\bu=(\bx-\by)/\|\bx-\by\|$. By~\cite[Th.~27.4]{rockafellar1970convex}, $(\bx,\by)$ is a minimizer over the convex set $\cl{\Dcal_C(\bX)}\times\Omega$ if and only if $-(\bu,-\bu)$ lies in its normal cone $N_{\cl{\Dcal_C(\bX)}}(\bx)\times N_{\Omega}(\by)$, i.e.,
\begin{equation}\label{eq:normalpair}
\by-\bx\in N_{\cl{\Dcal_C(\bX)}}(\bx),\qquad\bx-\by\in N_{\Omega}(\by).
\end{equation}
The second relation is \eqref{eq:optOmega}. For the first, $\cl{\Dcal_C(\bX)}=\{\bz\mid -H_i(\bz)\le0,\ i\in C\}$ with convex $-H_i$ and the Slater point $\bx_E$, so that $N_{\cl{\Dcal_C(\bX)}}(\bx)=\cone\{-\nabla H_i(\bx)\mid i\in C,\ H_i(\bx)=0\}$~\cite[Cor.~23.7.1, Cor.~23.8.1]{rockafellar1970convex}, where $H_i$ is differentiable at every $\bx\neq\bx_E$. Differentiating \eqref{eq:Hi} and using $r_i+\nu_i\|\bx-\bx_E\|=\|\bx-\bx_{P_i}\|$ at an active constraint gives $\nabla H_i(\bx)=2(\bx-\bx_{P_i})-2\nu_i(r_i+\nu_i\|\bx-\bx_E\|)\be_E(\bx)=2\|\bx-\bx_{P_i}\|(\be_{P_i}(\bx)-\nu_i\be_E(\bx))=2\|\bx-\bx_{P_i}\|\,\nabla\varphi_i(\bx;\bX)$, a positive multiple of \eqref{eq:gradphi}, since $\varphi_i(\bx_{P_i};\bX)<0$ excludes $\bx=\bx_{P_i}$. Hence the first relation in \eqref{eq:normalpair} is \eqref{eq:optD}. If $\bx\in\Dcal_C(\bX)$, both sides reduce to $\{\mathbf{0}\}$ and \eqref{eq:optD} fails, as it must. The proof is completed.
\end{proof}

The critical pair of the whole team is denoted by $(\bx^*,\by^*)\triangleq(\bx_{\Pcal},\by_{\Pcal})$; in Fig.~\ref{fig:model}, $\bx^*$ is the marked point and $\delta=\|\bx^*-\by^*\|$. The coalitions that carry the value are singled out as follows.

\begin{definition}[Basis and LP-Type Problem]\label{def:lptype}
At a state $\bX$, a coalition $B$ is a basis if $V_B(\bX)=V_{\Pcal}(\bX)$ and $V_C(\bX)<V_B(\bX)$ for every $C\subsetneq B$. Following~\cite{sharir1992combinatorial,matousek1996subexponential}, a pair $(\Pcal,w)$ with $w:2^{\Pcal}\to\Rbb\cup\{-\infty\}$ is an LP-type problem if, for all $F\subseteq G\subseteq\Pcal$ and $h\in\Pcal$, the monotonicity
\begin{subequations}\label{eq:lptype}
\begin{equation}\label{eq:monot}
w(F)\le w(G)
\end{equation}
holds and, whenever $-\infty<w(F)=w(G)$, the locality
\begin{equation}\label{eq:local}
w(G)<w(G\cup\{h\})\ \Longrightarrow\ w(F)<w(F\cup\{h\})
\end{equation}
\end{subequations}
holds; a set $B$ with $w(B')<w(B)$ for all $B'\subsetneq B$ is an LP-type basis, and the largest cardinality of an LP-type basis is the combinatorial dimension of $(\Pcal,w)$.
\end{definition}

\begin{theorem}[Value Envelope]\label{thm:envelope}
Let $\Gcal\in\Gfrak_d$ and let $\bX$ be a state satisfying \autoref{ass:initial}. Then the following statements hold.
\begin{propositionparts}
\item\label{part:ve-i} \textit{Envelope.} The value of the whole team is the upper envelope of the values of the coalitions of at most $d$ pursuers:
\begin{equation}\label{eq:envelope}
V_{\Pcal}(\bX)=\max_{C\subseteq\Pcal,\ |C|\le d}V_C(\bX).
\end{equation}
\item\label{part:ve-ii} \textit{Bases.} Bases exist, and every basis has at most $d$ members. If, in addition, \autoref{ass:regular} holds and $V_{\Pcal}(\bX)>0$, let $\bg_i=\nabla\varphi_i(\bx^*;\bX)$. Then $B$ is a basis if and only if
\begin{equation}\label{eq:basischar}
\begin{aligned}
&\varphi_i(\bx^*;\bX)=0,\quad\forall\,i\in B,\\
&\bx^*-\by^*\in\cone\{\bg_i\}_{i\in B}\setminus\textstyle\bigcup_{B'\subsetneq B}\cone\{\bg_i\}_{i\in B'},
\end{aligned}
\end{equation}
and, for every basis, $\{\bg_i\}_{i\in B}$ is linearly independent and the multipliers in
\begin{equation}\label{eq:basismult}
\bx^*-\by^*=\sum_{i\in B}\lambda_i\bg_i
\end{equation}
are unique and positive.
\item\label{part:ve-iii} \textit{Saddle point.} Under \autoref{ass:regular} with $V_{\Pcal}(\bX^0)>0$, let $B$ be a basis at $\bX^0$. If every $P_i$, $i\in B$, plays \eqref{eq:exit}, then $J_{\Pcal}\ge V_{\Pcal}(\bX^0)$ for every $\pi_E\in\Pi_E$, whatever the pursuers in $\Pcal\setminus B$ do; if the evader moves straight to $\bx^*$ at full speed, then $J_{\Pcal}\le V_{\Pcal}(\bX^0)$ for every strategy of the team.
\item\label{part:ve-iv} \textit{LP-type structure.} Under \autoref{ass:regular}, let $w(C)=V_C(\bX)$ if $V_C(\bX)>0$ and $w(C)=-\infty$ otherwise. Then $(\Pcal,w)$ is an LP-type problem of combinatorial dimension at most $d$, and, for every $B$ with $w(B)>-\infty$ and every $h\in\Pcal$,
\begin{equation}\label{eq:violation}
w(B\cup\{h\})>w(B)\iff\varphi_h(\bx_B;\bX)<0.
\end{equation}
\end{propositionparts}
\end{theorem}

\begin{proof}
\partref{part:ve-i} By \eqref{eq:DC}, $\Dcal_{\Pcal}\subseteq\Dcal_C$ for every $C$, so that $V_C\le V_{\Pcal}$ by \eqref{eq:valueC}, so that \eqref{eq:envelope} holds if $V_{\Pcal}(\bX)=0$. Let $V_{\Pcal}(\bX)>0$ and $\delta\in(0,V_{\Pcal}(\bX))$, and let $\Omega_\delta=\Omega+\delta\Ball$, a nonempty closed convex set. Every $\bz\in\Dcal_{\Pcal}(\bX)$ satisfies $\dist(\bz,\Omega)\ge V_{\Pcal}(\bX)>\delta$, so that $\Dcal_{\Pcal}(\bX)\cap\Omega_\delta=\emptyset$. \autoref{lem:helly} with $K_0=\Omega_\delta$ yields $C_\delta$ with $|C_\delta|\le d$ and $\Dcal_{C_\delta}(\bX)\cap\Omega_\delta=\emptyset$, i.e., $\dist(\bz,\Omega)>\delta$ on $\Dcal_{C_\delta}(\bX)$ and $V_{C_\delta}(\bX)\ge\delta$. Let $\delta_k\uparrow V_{\Pcal}(\bX)$. Since there are finitely many coalitions, some $\bar C$ with $|\bar C|\le d$ equals $C_{\delta_k}$ for infinitely many $k$, and $V_{\Pcal}(\bX)\ge\max_{|C|\le d}V_C(\bX)\ge V_{\bar C}(\bX)\ge\lim_{k\to\infty}\delta_k=V_{\Pcal}(\bX)$.

\partref{part:ve-ii} \Step{Existence and size.} An inclusion-minimal coalition $B$ with $V_B=V_{\Pcal}$ exists, since $\Pcal$ qualifies, and it is a basis. Applying \partref{part:ve-i} to the game whose pursuers are those of a basis $B$, which belongs to $\Gfrak_d$, gives $V_B=\max_{C\subseteq B,\,|C|\le d}V_C$; if $|B|>d$, the maximum runs over proper subsets of $B$, each with a smaller value, which is impossible.

\Step{Characterization.} Let \autoref{ass:regular} hold and $V_{\Pcal}>0$. By \proppartref{lem:critical}{part:cp-iii} applied to $\Pcal$, \eqref{eq:optOmega} holds at $(\bx^*,\by^*)$. For any $C$, $\bx^*\in\cl{\Dcal_{\Pcal}}\subseteq\cl{\Dcal_C}$, and \proppartref{lem:critical}{part:cp-ii}--\partref{part:cp-iii} give, with the active set $C(\bx^*)$,
\begin{equation}\label{eq:keyequiv}
V_C=V_{\Pcal}\iff\bx^*-\by^*\in\cone\{\bg_i\}_{i\in C(\bx^*)}:
\end{equation}
if $V_C=V_{\Pcal}$, then $(\bx^*,\by^*)$ attains $V_C>0$ and is the critical pair of $C$, which satisfies \eqref{eq:optD}; conversely, \eqref{eq:optD}--\eqref{eq:optOmega} make $(\bx^*,\by^*)$ a minimizer for $C$, so that $V_C=\|\bx^*-\by^*\|=V_{\Pcal}$. If a member $i$ of a basis $B$ were inactive at $\bx^*$, the cones in \eqref{eq:keyequiv} for $B$ and $B\setminus\{i\}$ would coincide and $V_{B\setminus\{i\}}=V_{\Pcal}$, a contradiction. Hence \eqref{eq:keyequiv} turns the definition of a basis into \eqref{eq:basischar}.

\Step{Independence.} Let $B$ be a basis and $\bx^*-\by^*=\sum_{i\in B}\lambda_i\bg_i$ with $\lambda_i\ge0$; by \eqref{eq:basischar}, $\lambda_i>0$ for all $i\in B$. Suppose that $\sum_{i\in B}\alpha_i\bg_i=\mathbf{0}$ with $\boldsymbol{\alpha}\neq\mathbf{0}$, where, replacing $\boldsymbol{\alpha}$ by $-\boldsymbol{\alpha}$ if necessary, $\alpha_i>0$ for some $i$. With $\theta=\min\{\lambda_i/\alpha_i\mid\alpha_i>0\}=\lambda_k/\alpha_k$, one has $\bx^*-\by^*=\sum_{i\in B}(\lambda_i-\theta\alpha_i)\bg_i$ with $\lambda_i-\theta\alpha_i\ge0$ for all $i\in B$ and $\lambda_k-\theta\alpha_k=0$, so that $\bx^*-\by^*\in\cone\{\bg_i\}_{i\in B\setminus\{k\}}$, which contradicts \eqref{eq:basischar}. Hence $\{\bg_i\}_{i\in B}$ is linearly independent, which again yields $|B|\le d$, and the multipliers in \eqref{eq:basismult} are unique.

\partref{part:ve-iii} Let every $P_i$, $i\in B$, play \eqref{eq:exit}. By \eqref{eq:trap} applied to $B$ and continuity, $\bx_E(t)\in\cl{\Dcal_B(\bX^0)}$ for $t\le t_f^B$, and $t_f^{\Pcal}\le t_f^B$ because a capture by $B$ is a capture by $\Pcal$; hence $J_{\Pcal}=\inf_{0\le t\le t_f^{\Pcal}}\dist(\bx_E(t),\Omega)\ge\dist(\cl{\Dcal_B(\bX^0)},\Omega)=V_B=V_{\Pcal}$. Conversely, let the evader move along $[\bx_E^0,\bx^*]$ at speed $v_E$, arriving at $t^*=\|\bx^*-\bx_E^0\|/v_E$. Since $\bx_E^0\in\Dcal_{\Pcal}(\bX^0)$ and $\bx^*\in\cl{\Dcal_{\Pcal}(\bX^0)}$, the half-open segment $[\bx_E^0,\bx^*)$ lies in $\Dcal_{\Pcal}(\bX^0)$~\cite[Th.~6.1]{rockafellar1970convex}, which is disjoint from $\Omega$; Step~1 of the proof of \autoref{lem:static} excludes a capture before $t^*$. Hence $t_f^{\Pcal}\ge t^*$ and $J_{\Pcal}\le\dist(\bx^*,\Omega)=V_{\Pcal}$.

\partref{part:ve-iv} \Step{Monotonicity.} If $F\subseteq G$, then $\cl{\Dcal_G}\subseteq\cl{\Dcal_F}$, $V_F\le V_G$, and \eqref{eq:monot} follows, with $-\infty$ the smallest value.

\Step{Locality.} Let $F\subseteq G$ and $-\infty<w(F)=w(G)<w(G\cup\{h\})$, and suppose that $w(F\cup\{h\})=w(F)$. The critical pair of $G$ lies in $\cl{\Dcal_F}\times\Omega$ and attains $V_F$, so by \proppartref{lem:critical}{part:cp-ii} it is the critical pair of $F$; likewise the critical pair of $F\cup\{h\}$ is that of $F$. Hence $\bx_G=\bx_F=\bx_{F\cup\{h\}}\in\cl{A_h(\bX)}$, so that $\bx_G\in\cl{\Dcal_G}\cap\cl{A_h}=\cl{\Dcal_{G\cup\{h\}}}$ and $V_{G\cup\{h\}}\le\|\bx_G-\by_G\|=V_G$, a contradiction. Hence \eqref{eq:local} holds.

\Step{Dimension and violation.} An LP-type basis $B$ with $w(B)=-\infty$ must be empty, and one with $w(B)>-\infty$ is a basis of the game whose pursuers are those of $B$; by \partref{part:ve-ii}, $|B|\le d$. For \eqref{eq:violation}, if $\varphi_h(\bx_B;\bX)\ge0$, then $\bx_B\in\cl{\Dcal_{B\cup\{h\}}}$ and $V_{B\cup\{h\}}\le V_B$, so that equality holds by \eqref{eq:monot}; if $\varphi_h(\bx_B;\bX)<0$ and $w(B\cup\{h\})=w(B)$, the critical pair of $B\cup\{h\}$ would be that of $B$, with $\bx_B\in\cl{A_h}$, a contradiction. The proof is completed.
\end{proof}

By \eqref{eq:timeadv}, the violation test \eqref{eq:violation} has a game-theoretic reading: a pursuer $P_h$ improves on a coalition $B$ if and only if it reaches the critical point $\bx_B$ of $B$, within its capture radius, strictly before the evader does. Each value is a convex program: by \proppartref{lem:trichotomy}{part:tri-ii}, $V_C(\bX)$ is the minimum of $\|\bx-\by\|$ subject to $H_i(\bx)\ge0$, $i\in C$, and $\by\in\Omega$, with concave $H_i$. For $C=\Pcal$, this program yields $V_{\Pcal}$, and a basis is read off its multipliers by the reduction in the proof of \partref{part:ve-ii}, which removes pursuers until the gradients are linearly independent. Alternatively, starting from a coalition $B_0$ with $V_{B_0}(\bX)>0$, such as a basis at a nearby state, the randomized algorithm of~\cite{sharir1992combinatorial} computes $V_{\Pcal}$ and a basis with an expected number of violation tests and of basis computations on at most $d+1$ pursuers that is linear in $N$ for fixed $d$; the connection between Helly-type theorems and LP-type problems is due to~\cite{amenta1994helly}. By \partref{part:ve-iii}, the value is realized by at most $d$ pursuers, and the remaining $N-|B|\ge N-d$ pursuers are free for other tasks.

\begin{remark}[Role of Assumption~\ref{ass:regular}]\label{rem:regular}
The LP-type structure of \autoref{thm:envelope}\partref{part:ve-iv} may fail without \autoref{ass:regular}. Let $d=2$, $\nu_i=1$, $r_i=0$, $\bx_E=\mathbf{0}$, $\bx_{P_1}=(0,4)$, $\bx_{P_2}=(0.4,0)$, $\bx_{P_3}=(-1.6,1.6)$ and $\Omega=[-1,1]\times[3,5]$, so that the dominance regions are the half-planes $A_1=\{z_2<2\}$, $A_2=\{z_1<0.2\}$ and $A_3=\{z_2-z_1<1.6\}$. Then $w(\{1\})=w(\{1,2\})=1<w(\{1,2,3\})=1.2$, whereas $w(\{1,3\})=1$, which violates \eqref{eq:local}: the closest pairs of $\{P_1\}$ fill a segment, of which $P_3$ removes only a part.
\end{remark}

In \autoref{ex:spatial}, the critical point $\bx^*=(3.392,4.883,5.318)$ lies on $\partial A_1$, $\partial A_2$ and $\partial A_3$, whereas $\varphi_4(\bx^*;\bX)=1.882>0$ and $P_4$ is inactive. The gradients satisfy $\det[\bg_1,\bg_2,\bg_3]=1.163$, and \eqref{eq:basismult} holds with $\boldsymbol{\lambda}=(0.124,0.121,0.186)$, so that $\{P_1,P_2,P_3\}$ is the unique basis by \eqref{eq:basischar}.

The basis of the initial state remains a basis along the saddle-point trajectory, as follows.

\begin{proposition}[Basis Invariance]\label{prop:invariance}
Under \autoref{ass:regular} with $V_{\Pcal}(\bX^0)>0$, let $B$ be a basis at $\bX^0$, let the evader move along $[\bx_E^0,\bx^*]$ at speed $v_E$, let every $P_i$, $i\in B$, play \eqref{eq:exit}, and let the pursuers in $\Pcal\setminus B$ move arbitrarily. Then, for every $t\in[0,t^*)$ with $t^*=\|\bx^*-\bx_E^0\|/v_E$, the following statements hold.
\begin{propositionparts}
\item\label{part:bi-i} Every $P_i$, $i\in B$, moves along $[\bx_{P_i}^0,\bx^*]$ at full speed, and its exit point \eqref{eq:exitpoint} is $\bx^*$.
\item\label{part:bi-ii} $V_{\Pcal}(\bX(t))=V_B(\bX(t))=V_{\Pcal}(\bX^0)$, $(\bx^*,\by^*)$ is the critical pair of $\Pcal$ at $\bX(t)$, and $B$ is a basis at $\bX(t)$, with the multipliers in \eqref{eq:basismult} independent of $t$.
\end{propositionparts}
\end{proposition}

\begin{proof}
By the proof of \autoref{thm:envelope}\partref{part:ve-iii}, no capture occurs on $[0,t^*)$, so that the dominance regions at $\bX(t)$ are defined. Let $\hat\bu_E=(\bx^*-\bx_E^0)/\|\bx^*-\bx_E^0\|$, so that $\|\bx^*-\bx_E(t)\|=\|\bx^*-\bx_E^0\|-v_Et>0$.

\partref{part:bi-i} Let $i\in B$, and let $P_i$ move from $\bx_{P_i}^0$ toward $\bx^*$ at speed $v_i$. As long as $\bx_{P_i}(t)\neq\bx^*$, one has $\|\bx^*-\bx_{P_i}(t)\|=\|\bx^*-\bx_{P_i}^0\|-v_it$, and \eqref{eq:basischar} gives $\varphi_i(\bx^*;\bX(t))=\varphi_i(\bx^*;\bX^0)-(v_i-\nu_iv_E)t=0$, i.e., $\|\bx^*-\bx_{P_i}(t)\|=r_i+\nu_i\|\bx^*-\bx_E(t)\|>0$; hence the identity holds on $[0,t^*)$. Thus $\bx^*\in\partial A_i(\bX(t))$ lies on the ray $\{\bx_E(t)+s\hat\bu_E\mid s\ge0\}$, which meets $\partial A_i(\bX(t))$ only at the distance $\varrho_i(\hat\bu_E)$ by \proppartref{lem:trichotomy}{part:tri-iii}. Hence $\bvartheta_i(t)=\bx^*$, \eqref{eq:exit} prescribes exactly this motion, and the assumed uniqueness of trajectories proves \partref{part:bi-i}.

\partref{part:bi-ii} By \partref{part:bi-i}, the unit vectors $\be_{P_i}(\bx^*)$ and $\be_E(\bx^*)$ at $\bX(t)$ are those at $\bX^0$, so that the gradients $\bg_i$, $i\in B$, do not depend on $t$, and every $i\in B$ is active at $\bx^*$. Hence $(\bx^*,\by^*)$ satisfies \eqref{eq:optD} for $B$ at $\bX(t)$ with the multipliers of \eqref{eq:basismult}, \eqref{eq:optOmega} is unchanged, and \proppartref{lem:critical}{part:cp-iii} gives $V_B(\bX(t))=\|\bx^*-\by^*\|=V_{\Pcal}(\bX^0)$. For every $j\in\Pcal$, whatever $P_j$ does, $\|\bx^*-\bx_{P_j}(t)\|\ge\|\bx^*-\bx_{P_j}^0\|-v_jt$ gives $\varphi_j(\bx^*;\bX(t))\ge\varphi_j(\bx^*;\bX^0)\ge0$, i.e., $\bx^*\in\cl{\Dcal_{\Pcal}(\bX(t))}$ and $V_{\Pcal}(\bX(t))\le\dist(\bx^*,\Omega)=V_{\Pcal}(\bX^0)$. With $V_B\le V_{\Pcal}$, this yields $V_{\Pcal}(\bX(t))=V_B(\bX(t))=V_{\Pcal}(\bX^0)$, so that $(\bx^*,\by^*)$ attains $V_{\Pcal}(\bX(t))$ and is the critical pair of $\Pcal$ at $\bX(t)$ by \proppartref{lem:critical}{part:cp-ii}. Finally, $\bx^*$, $\by^*$ and the cones in \eqref{eq:basischar} are those at $\bX^0$, so that \eqref{eq:basischar} holds at $\bX(t)$ and $B$ is a basis at $\bX(t)$. The proof is completed.
\end{proof}

By \autoref{prop:invariance}, the members of the basis run straight to $\bx^*$, the value is constant along the saddle-point trajectory, as the dynamic programming principle requires, and the pursuers in $\Pcal\setminus B$ can be reassigned at any time without lowering it. If the evader leaves $[\bx_E^0,\bx^*]$, then $\Dcal_B(\bX(t))\subseteq\Dcal_B(\bX^0)$ by \eqref{eq:nested}, so that $V_{\Pcal}(\bX(t))\ge V_B(\bX(t))\ge V_{\Pcal}(\bX^0)$. Hence, in contrast to the receding-horizon matching of~\cite{yan2025pursuit,yan2026pursuit}, the coalition chosen at the initial time secures the value without replanning.

The proofs of \autoref{thm:helly}\partref{part:hb-i} and \autoref{thm:envelope}\partref{part:ve-i} use only the convexity of the sets involved, which yields the following corollary; it also covers sufficient winning conditions, for which several published bounds were derived.

\begin{corollary}[Abstract Helly Bound]\label{cor:abstract}
Consider a reach--avoid game in $\Rbb^d$ with arbitrary dynamics and information pattern, a state $\bX$, a nonempty convex set $\Omega'$, and convex sets $A_i(\bX)$, $i\in\Pcal$, with a common point. Call a coalition $C$ certified if $\Omega'\cap\bigcap_{i\in C}A_i(\bX)=\emptyset$, and suppose that
\begin{equation}\label{eq:abstract}
C\ \text{is certified}\ \Longrightarrow\ \bX\in\Wcal_C,\qquad\forall\,C\subseteq\Pcal.
\end{equation}
Then every certified coalition contains a certified, hence winning, coalition of at most $d$ members, and, if \eqref{eq:abstract} is an equivalence, every inclusion-minimal winning coalition has at most $d$ members. If, moreover, $V_C(\bX)=\inf\{g(\bz)\mid\bz\in\bigcap_{i\in C}A_i(\bX)\}$ for every $C$, with a quasiconvex function $g$, then $V_{\Pcal}(\bX)=\max_{|C|\le d}V_C(\bX)$.
\end{corollary}

\begin{proof}
For a certified $C$, \autoref{lem:helly} with $K_0=\Omega'$ yields a certified $C'\subseteq C$ with $|C'|\le d$, which wins by \eqref{eq:abstract}; if \eqref{eq:abstract} is an equivalence and $C$ is an inclusion-minimal winning coalition, then $C$ is certified and $C'=C$. For the last claim, the proof of \autoref{thm:envelope}\partref{part:ve-i} applies with the convex sublevel set $\{\bz\mid g(\bz)\le\delta\}$ in place of $\Omega_\delta$; if this set is empty, $C_\delta=\emptyset$. The proof is completed.
\end{proof}

\begin{table*}[!t]
\caption{Published Coalition Bounds Recovered by the HeRA Framework}
\label{tab:unify}
\centering
\footnotesize
\renewcommand{\arraystretch}{1.25}
\newcolumntype{L}[1]{>{\raggedright\arraybackslash}p{#1}}
\begin{tabular}{@{}L{1.05cm}L{3.25cm}L{3.35cm}L{1.75cm}L{2.85cm}L{3.4cm}@{}}
\hline\hline
Ref. & Setting & Boundary of $A_i$ & Target & Published bound & Recovered by\\
\hline
\cite{yan2022matching} & $\Rbb^3$, heterogeneous simple motion, $\nu_i>1$ & strictly convex evasion spaces & half-space & at most $3$ pursuers~\cite[Lem.~3.3]{yan2022matching} & \autoref{thm:helly}, $d=3$\\
\cite{deng2024multiple} & $\Rbb^2$, constant flow field, equal speeds & dominance boundary in the flow, convex or concave~\cite[Lem.~1]{deng2024multiple} & disk & at most $2$ pursuers~\cite[Th.~5]{deng2024multiple} & \autoref{cor:abstract}, $d=2$, if every $A_i$ is convex\\
\cite{yan2025pursuit} & $\Rbb^2$, polygonal obstacles, goal-visible pursuers & Cartesian ovals, obstacles ignored & convex & at most $2$ pursuers, certified~\cite[Rem.~6]{yan2025pursuit} & \autoref{cor:abstract}, $d=2$\\
\cite{yan2026pursuit} & $\Rbb^2$, $\nu_i>1$, $r_i\ge0$ & Cartesian ovals & $N_g$ convex subregions & at most $2N_g$ pursuers, certified~\cite[Lem.~2]{yan2026pursuit} & \autoref{thm:unions}, $K=N_g$, exact coalitions\\
\cite{li2026geometric} & $\Rbb^2$, equal speeds, delayed attacker & hyperbola branches ($\nu_i=1$, $r_i$ = head start) & point & at most $2$ active defenders~\cite[Th.~5]{li2026geometric} & \autoref{thm:envelope}\partref{part:ve-ii}--\partref{part:ve-iii}\\
\cite{ma2026cooperative} & $\Rbb^3$, homogeneous, $\nu>1$, $r>0$ & Cartesian ovaloids & convex, compact & at most $3$ active pursuers~\cite[Cor.~1]{ma2026cooperative} & \autoref{thm:envelope}\partref{part:ve-ii}, $d=3$\\
\cite{liu2026coordinated} & $\Rbb^n$, $\nu_i\ge1$, $r_i>0$ & Cartesian ovaloids & convex & at most $n$ defenders if $V_C>0$ & \autoref{thm:helly}, also if $V_C=0$\\
\cite{lee2024solutions} & $\Rbb^n$, $\nu_i>1$, $r_i\ge0$ & Cartesian ovaloids & convex & none stated & \autoref{thm:envelope}: at most $n$\\
\cite{huang2026value} & $\Rbb^n$, $\nu_i>1$, terminal cost $g$ & Cartesian ovaloids & sublevel sets of $g$ & none stated & \autoref{cor:abstract} if $g$ is quasiconvex; \autoref{cor:nonconvex} if its sublevel sets are unions of $K$ convex sets\\
\hline\hline
\end{tabular}
\end{table*}

\autoref{tab:unify} lists the published coalition bounds, each the case $d\in\{2,3\}$ of the same combinatorial fact: the certified bound of~\cite{yan2025pursuit} is an instance of \eqref{eq:abstract}, that of~\cite{yan2026pursuit} is matched by \autoref{thm:unions} for the exact coalitions, and that of~\cite{deng2024multiple} is recovered when the dominance regions in the flow are convex, which fails in general~\cite[Sec.~III]{deng2024multiple}.

\begin{remark}[Kinks, Switching and LICQ]\label{rem:kinks}
Where two bases $B\neq B'$ tie and $V_B$, $V_{B'}$ are differentiable with $\nabla V_B\neq\nabla V_{B'}$, $V_{\Pcal}$ has a convex kink by \eqref{eq:envelope}, so that the coalition-switching surfaces $\{V_B=V_{B'}=V_{\Pcal}\}$ are singular surfaces of the game. This agrees with~\cite[Th.~1]{lee2024solutions}, where the value is shown to be continuously differentiable, at the states with a positive value, exactly where the linear independence constraint qualification (LICQ) holds: by \autoref{thm:envelope}\partref{part:ve-ii}, the LICQ holds for every basis separately, whereas on a switching surface all members of $B\cup B'$ are active at $\bx^*$, and, since $\bx^*-\by^*$ then has two distinct positive representations, their gradients are linearly dependent and the LICQ fails for the whole team, as in \autoref{ex:envelope}.
\end{remark}

\begin{figure}[!t]
\centerline{\includegraphics[width=0.88\columnwidth]{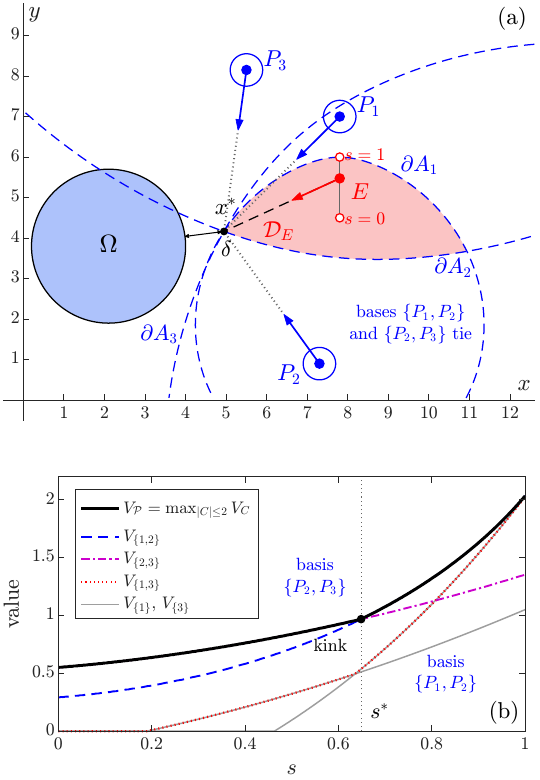}}
\caption{\autoref{ex:envelope}: coalition switching along the path $\bx_E(s)=(7.8,\,4.5+1.5s)$, $s\in[0,1]$ (gray). (a) At $s^*=0.649$, the bases $\{P_1,P_2\}$ and $\{P_2,P_3\}$ tie at $\bx^*$. (b) The values $V_C(s)$ for $|C|\le2$ ($V_{\{2\}}\equiv0$) and their upper envelope $V_{\Pcal}$, with a convex kink at $s^*$.}
\label{fig:envelope}
\end{figure}

\begin{example}[Value Envelope]\label{ex:envelope}
Let $d=2$, $v_i=1.5$, $v_E=1.3$ and $r_i=0.4$, let $\Omega$ be the disk of radius $1.9$ centered at $(2.1,3.8)$, and let $\bx_{P_1}=(7.8,7.0)$, $\bx_{P_2}=(7.3,0.9)$ and $\bx_{P_3}=(5.5,8.15)$. The evader is placed at $\bx_E(s)=(7.8,\,4.5+1.5s)$, and the values $V_C(s)$ of all seven coalitions are computed at $301$ values of $s$ by convex programming. As shown in Fig.~\ref{fig:envelope}(b), the maximum of the six values with $|C|\le2$ coincides with $V_{\Pcal}(s)$ at every sample within $10^{-9}$, as \eqref{eq:envelope} predicts. The unique basis is $\{P_2,P_3\}$ for $s<s^*=0.649$ and $\{P_1,P_2\}$ for $s>s^*$. Although $P_3$ and $P_1$ win alone for $s>0.19$ and $s>0.463$, they are never bases, since $V_{\{1\}}\le V_{\Pcal}-0.006$ and $V_{\{3\}}\le V_{\Pcal}-0.45$ along the path. At $s^*$, the dominance boundaries of the three pursuers pass through the critical point $\bx^*=(4.944,4.164)$ (Fig.~\ref{fig:envelope}(a)), their three gradients in $\Rbb^2$ are linearly dependent, and the one-sided slopes of $V_{\Pcal}$ are $0.94$ and $1.98$, a convex kink at the value $0.967$, in agreement with \autoref{rem:kinks}.
\end{example}

The bounded size of the coalitions also governs the assignment of pursuers to several evaders. Let the evaders $E_j$, $j\in\Ecal\triangleq\{1,\dots,M\}$, obey \eqref{eq:dynE}, aim at the same target region and satisfy Assumptions~\ref{ass:speed}--\ref{ass:initial}, and let $A_i^{(j)}$, $\Dcal_C^{(j)}$ and $\Wcal_C^{(j)}$ denote the objects of \autoref{sec:problem} for the pair formed by $C$ and $E_j$. An assignment is a family $\Acal=\{(C_j,j)\}_{j\in\Ecal'}$ of pairwise disjoint coalitions indexed by distinct evaders, under which every $P_i$, $i\in C_j$, plays \eqref{eq:exit} against $E_j$. Since \eqref{eq:exit} involves only $P_i$ and $E_j$, \autoref{lem:static} shows that $E_j$ is defeated, whatever the other players do, whenever $\bX\in\Wcal_{C_j}^{(j)}$. The number of evaders defeated by assignment is therefore $n(\bX)=\max_{\Acal}\sum_{(C,j)\in\Acal}\ind{\bX\in\Wcal_C^{(j)}}$; since one pursuer may also guard several evaders, it is a lower bound on the number of evaders that the team can defeat.

\begin{definition}[Coalition Hypergraph]\label{def:hypergraph}
The coalition hypergraph $\Hcal(\bX)$ has the vertex set $\Pcal\cup\Ecal$, regarded as disjoint, and the hyperedges $C\cup\{j\}$, where $C$ is an inclusion-minimal coalition with $\bX\in\Wcal_C^{(j)}$. A matching of $\Hcal(\bX)$ is a set of pairwise disjoint hyperedges, and $\mu(\Hcal(\bX))$ is the largest cardinality of a matching.
\end{definition}

\begin{theorem}[Coalition Packing]\label{thm:packing}
Let the game of every evader $E_j$ against $\Pcal$ belong to $\Gfrak_d$. Then the following statements hold.
\begin{propositionparts}
\item\label{part:cpk-i} \textit{Bounded hyperedges.} Every hyperedge of $\Hcal(\bX)$ has at most $d+1$ vertices, exactly one of which is an evader, and $\Hcal(\bX)$ has at most $M\sum_{k=1}^{d}\binom{N}{k}$ hyperedges, each of which is recognized by deciding whether $\Dcal_C^{(j)}(\bX)\cap\Omega=\emptyset$.
\item\label{part:cpk-ii} \textit{Packing.} The number of evaders defeated by assignment equals the matching number:
\begin{equation}\label{eq:packing}
n(\bX)=\mu\big(\Hcal(\bX)\big).
\end{equation}
\item\label{part:cpk-iii} \textit{Approximation.} For every $\epsilon>0$, a matching that defeats at least $\mu(\Hcal(\bX))/\big(\frac{d+2}{3}+\epsilon\big)$ evaders is computed in time polynomial in $N$ and $M$ for fixed $d$ and $\epsilon$~\cite{cygan2013improved}.
\end{propositionparts}
\end{theorem}

\begin{proof}
\partref{part:cpk-i} By \autoref{thm:helly}\partref{part:hb-i} applied to the pair formed by $\Pcal$ and $E_j$, every inclusion-minimal winning coalition against $E_j$ has at most $d$ members, and there are at most $\sum_{k=1}^d\binom{N}{k}$ coalitions of this size; membership in $\Wcal_C^{(j)}$ is decided by \eqref{eq:staticP}.

\partref{part:cpk-ii} Given an assignment, shrink every coalition $C_j$ with $\bX\in\Wcal_{C_j}^{(j)}$ to an inclusion-minimal winning subcoalition; the resulting hyperedges are pairwise disjoint, so that $n(\bX)\le\mu(\Hcal(\bX))$. Conversely, a matching is an assignment that defeats every evader in it, and $n(\bX)\ge\mu(\Hcal(\bX))$.

\partref{part:cpk-iii} By \partref{part:cpk-i}, this is a $(d+1)$-set packing problem with polynomially many sets for fixed $d$, to which the local search of~\cite{cygan2013improved} applies with the ratio $\frac{d+2}{3}+\epsilon$. The proof is completed.
\end{proof}

\begin{figure}[!t]
\centerline{\includegraphics[width=0.88\columnwidth]{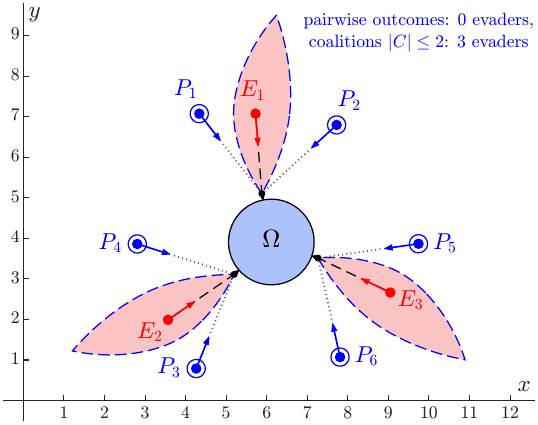}}
\caption{\autoref{ex:packing}: three evaders and six pursuers ($v_i=1.5$, $v_E=1.3$, $r_i=0.222$; $\Omega$ has radius $1.055$). The shaded regions are $\Dcal^{(j)}_{C_j}$ for $C_1=\{P_1,P_2\}$, $C_2=\{P_3,P_4\}$ and $C_3=\{P_5,P_6\}$, each at the distance $\delta_j=0.162$ from $\Omega$; line styles are those of Fig.~\ref{fig:model}. No single pursuer wins, whereas the coalition packing defeats all three evaders.}
\label{fig:packing}
\end{figure}

\begin{example}[Coalition Packing]\label{ex:packing}
Fig.~\ref{fig:packing} copies the evader and the pursuers $P_1$ and $P_2$ of Fig.~\ref{fig:model}, scaled by $0.555$, three times about the center of $\Omega$ at intervals of $120^\circ$. For each of the $18$ pairs of a pursuer and an evader, the dominance region $A_i^{(j)}$ reaches into $\Omega$ to a depth of at least $0.200$, so that every singleton loses. The graph of pairwise outcomes of~\cite{chen2017multiplayer} has no edge. By \autoref{thm:packing}\partref{part:cpk-i}, it suffices to examine the $\binom{6}{1}+\binom{6}{2}=21$ coalitions of at most two pursuers per evader, instead of $2^6-1=63$; exactly the three coalitions $\{P_1,P_2\}$, $\{P_3,P_4\}$ and $\{P_5,P_6\}$ win, against $E_1$, $E_2$ and $E_3$, with the safe distances $\delta_j=0.162$. Hence $\mu(\Hcal(\bX))=3$, and the assignment defeats all three evaders.
\end{example}

\begin{remark}[Assignment Literature]\label{rem:assignment}
The coalition assignment is NP-hard~\cite{yan2022matching,yan2024multiplayer}, and a sequential matching defeats at least $\frac13$ of the optimal number of evaders in $\Rbb^3$ and $\frac12$ of it in the plane~\cite[Th.~4.2]{yan2022matching}. \autoref{thm:packing} raises them, in every dimension, to the ratio $\frac{d+2}{3}+\epsilon$ of~\cite{cygan2013improved}, which improves the ratio $\frac{d+1}{2}+\epsilon$ of~\cite{hurkens1989size}, i.e., to nearly $\frac35$ in $\Rbb^3$ and $\frac34$ in the plane. When all minimal winning coalitions are singletons, $\Hcal(\bX)$ is a bipartite graph, and \eqref{eq:packing} is solved exactly by maximum matching, as in~\cite{chen2017multiplayer}; \autoref{ex:packing} shows that the singleton graph may miss every evader that coalitions of $d$ pursuers defeat.
\end{remark}

\section{Helly Numbers Beyond Convexity}\label{sec:beyond}

\autoref{thm:helly} rests on the convexity of every member of the family \eqref{eq:family}, which is supplied by \hypref{hyp:speed}--\hypref{hyp:space}. This section shows that each of the three hypotheses is necessary: dropping one of them, while keeping the other two, raises the Helly number above $d+1$ in every dimension, and, for \hypref{hyp:speed} and \hypref{hyp:space}, without any bound. To treat obstacles, the setting of \autoref{sec:problem} is generalized. The players move in an open connected set $F\subseteq\Rbb^d$, the free space, equipped with the geodesic distance
\begin{equation}\label{eq:geodesic}
d_F(\bx,\by)=\inf\big\{\ell(\gamma)\;\big|\;\gamma\ \text{a path in}\ F\ \text{from}\ \bx\ \text{to}\ \by\big\},
\end{equation}
where $\ell(\gamma)$ is the length of a rectifiable path $\gamma$. The trajectories of \eqref{eq:dynamics} are required to stay in $F$, $P_i$ captures $E$ when $d_F(\bx_{P_i},\bx_E)\le r_i$, and the evader wins against $C$ if it reaches $\Omega\cap F$ strictly before being captured; the winning regions are defined by \eqref{eq:winning}, \autoref{ass:initial} is read with $d_F$, and \eqref{eq:monotone} holds verbatim. For $F=\Rbb^d$, $d_F(\bx,\by)=\|\bx-\by\|$ and the game is that of \autoref{sec:problem}. Two elementary certificates, one for each side, hold in every free space.

\begin{lemma}[Clearance and Fence]\label{lem:clearance}
Let $C$ be a coalition, $\bX^0$ an initial state in $F$, and $K_C=\bigcup_{i\in C}\{\bz\in F\mid d_F(\bx_{P_i}^0,\bz)\le r_i\}$. Consider the conditions
\begin{subequations}\label{eq:certificates}
\begin{align}
&d_F\big(\bx_{P_i}^0,\gamma(s)\big)>r_i+\nu_is,\quad\forall\,s\in[0,L],\ \forall\,i\in C,\label{eq:clearance}\\
&\gamma'\cap K_C\neq\emptyset\ \ \text{for every path}\ \gamma'\ \text{in}\ F\ \text{from}\ \bx_E^0\ \text{to}\ \Omega\cap F,\label{eq:fence}
\end{align}
\end{subequations}
where $\gamma:[0,L]\to F$ is a path parametrized by arc length with $\gamma(0)=\bx_E^0$ and $\gamma(L)\in\Omega$. Then the following statements hold.
\begin{propositionparts}
\item\label{part:cf-i} \textit{Clearance.} If \eqref{eq:clearance} holds, the evader wins against $C$ by moving along $\gamma$ at full speed, i.e., $\bX^0\in\Wcal_C^E$.
\item\label{part:cf-ii} \textit{Fence.} If \eqref{eq:fence} holds, $C$ wins by standing still, i.e., $\bX^0\in\Wcal_C$.
\end{propositionparts}
\end{lemma}

\begin{proof}
\partref{part:cf-i} Let $\bx_E(t)=\gamma(v_Et)$ for $t\in[0,L/v_E]$. The trajectory of $P_i$ on $[0,t]$ is a path in $F$ of length at most $v_it$, so that $d_F(\bx_{P_i}(t),\bx_{P_i}^0)\le v_it=\nu_is$ with $s=v_Et$, and the triangle inequality for $d_F$ and \eqref{eq:clearance} give $d_F(\bx_{P_i}(t),\bx_E(t))\ge d_F(\bx_{P_i}^0,\gamma(s))-\nu_is>r_i$. Hence no member of $C$ captures the evader on $[0,L/v_E]$, whereas $t_\Omega\le L/v_E$ because $\gamma(L)\in\Omega$; thus $\omega_C=1$.

\partref{part:cf-ii} Let every $P_i$, $i\in C$, set $\bu_{P_i}\equiv\mathbf{0}$. For an evader strategy with $t_\Omega<+\infty$, the restriction of $\bx_E$ to $[0,t_\Omega]$ is a path in $F$ from $\bx_E^0$ to $\bx_E(t_\Omega)\in\Omega\cap F$, which meets $K_C$ at some $t\le t_\Omega$ by \eqref{eq:fence}; there, $d_F(\bx_{P_i}^0,\bx_E(t))\le r_i$ for some $i\in C$, so that $t_c^C\le t\le t_\Omega$ and $\omega_C=0$. If $t_\Omega=+\infty$, then $\omega_C=0$ trivially. The proof is completed.
\end{proof}

\autoref{lem:clearance}\partref{part:cf-i} is the geodesic form of Step~1 in the proof of \autoref{lem:static}, and \partref{part:cf-ii} is the covering counterpart of the non-expansion in Steps~2--3, available for every speed ratio and free space. The first relaxation concerns the speed.

\begin{theorem}[Slow Pursuers]\label{thm:slow}
Let $d\ge2$, $N\ge2$ and $\nu\in(0,\frac{1}{10}]$. Let the evader start at $\mathbf{0}$ and $P_j$ at $\bc_j=3^j\bar\be_1$ with $r_j=3^j/2$ and $\nu_j=\nu$, $j\in\Pcal$, and let $\Omega=\{t\bar\be_1\mid\frac32\le t\le\frac{3^{N+1}}{2}\}$. Then the following statements hold.
\begin{propositionparts}
\item\label{part:sp-i} \textit{Fence.} The whole team wins: $\bX^0\in\Wcal_{\Pcal}$.
\item\label{part:sp-ii} \textit{Escape.} Every coalition of $N-1$ pursuers loses: $\bX^0\in\Wcal^E_{\Pcal\setminus\{k\}}$ for all $k$. Hence $\kappa(\Gcal,\bX^0)=N$.
\item\label{part:sp-iii} \textit{Growth.} The class $\Gfrak_d^{(\nu)}$ of the games in $\Rbb^d$ satisfying \hypref{hyp:target}, \hypref{hyp:space} and $\nu_i=\nu$ for all $i$ has $h(\Gfrak_d^{(\nu)})=+\infty$ for every $\nu\in(0,\frac{1}{10}]$.
\end{propositionparts}
\end{theorem}

\begin{proof}
\partref{part:sp-i} On the axis, the capture ball of $P_j$ covers $\{t\bar\be_1\mid\frac{3^j}{2}\le t\le\frac{3^{j+1}}{2}\}$, so that $\Omega\subseteq K_{\Pcal}$, and \proppartref{lem:clearance}{part:cf-ii} applies.

\partref{part:sp-ii} Fix $k$. Since \eqref{eq:clearance} is invariant under scaling all positions, radii, lengths and $\Omega$ by $3^{-k}$, the removed pursuer may be taken at $\bar\be_1$ and the others at $\bc_m=3^m\bar\be_1$ with $r_m=3^m/2$ for integers $m\neq0$. Let $\gamma$ consist of the segment from $\mathbf{0}$ to $\mathbf{p}=\bar\be_1+\frac34\bar\be_2$, of length $\frac54$, and the segment from $\mathbf{p}$ to $\bar\be_1$, of length $\frac34$, where $\bar\be_1\in3^{-k}\Omega$ since $1\le k\le N$. On the first segment, $\gamma(s)=\frac{s}{5}(4\bar\be_1+3\bar\be_2)$ and, with $\epsilon=3^m$,
\begin{equation}\label{eq:quadclear}
\|\gamma(s)-\bc_m\|^2-(r_m+\nu s)^2=(1-\nu^2)s^2-\big(\tfrac85+\nu\big)\epsilon s+\tfrac34\epsilon^2,
\end{equation}
which is positive for all $s$, since its discriminant is negative: $(\frac85+\nu)^2\le2.89<2.97\le3(1-\nu^2)$. On the second segment, the first coordinate of $\gamma(s)$ is $1$, whereas the capture ball of $P_m$ lies in $\{z_1\ge\frac32\}$ if $m\ge1$ and in $\{z_1\le\frac12\}$ if $m\le-1$, so that $\|\gamma(s)-\bc_m\|-r_m\ge\frac12>2\nu\ge\nu s$. Hence \eqref{eq:clearance} holds for all $m\neq0$, and \proppartref{lem:clearance}{part:cf-i} gives $\bX^0\in\Wcal^E_{\Pcal\setminus\{k\}}$. Every coalition of fewer than $N$ pursuers lies in some $\Pcal\setminus\{k\}$ and loses by \eqref{eq:monotone}.

\partref{part:sp-iii} The game belongs to $\Gfrak_d^{(\nu)}$, and $N$ is arbitrary. The proof is completed.
\end{proof}

\begin{remark}[Equal Capture Radii]\label{rem:equal}
With equal capture radii $r_i=r$, a fence of size $N$ is forced for $\nu<\nu_N\triangleq\eta_N/((1+\pi)R)$, where $\rho=r/\sin\frac{\pi}{N}$, $R=\rho+2r$, $\eta_N=r(2\cos\frac{\pi}{N}-1)$ and $N\ge4$. Place $E$ at $\mathbf{0}$, $P_k$ at $\bc_k=\rho[\cos\frac{2\pi k}{N},\sin\frac{2\pi k}{N}]^{\top}$ and the disk $\Omega$ of radius $r$ at $(-R-r,0)$. The sides of the $N$-gon of the pursuers have the length $2r$, so that the team wins by \proppartref{lem:clearance}{part:cf-ii}. Without $P_k$, the evader runs from $\mathbf{0}$ to $R\bc_k/\rho$ and along the circle of radius $R$ to $(-R,0)\in\Omega$, a path of length at most $(1+\pi)R$, whose distance to every $\bc_j$, $j\neq k$, is at least $\rho\min\{\sin\frac{2\pi}{N},1\}=2r\cos\frac{\pi}{N}=r+\eta_N$ on the segment and $R-\rho=2r$ on the arc; it escapes by \proppartref{lem:clearance}{part:cf-i}, since $\nu(1+\pi)R<\eta_N$. As $2\cos\frac{\pi}{N}-1\ge\sqrt2-1$, $1+2\sin\frac{\pi}{N}\le1+\sqrt2$ and $\sin\frac{\pi}{N}\ge\frac{2}{N}$, one has $\nu_N\ge c_0/N$ with $c_0=2(3-2\sqrt2)/(1+\pi)\approx0.0829$, so that, for $0<\nu<c_0/4$ and $N=\lceil c_0/\nu\rceil-1\ge4$, the planar games with $\nu_i=\nu$, equal capture radii, \hypref{hyp:target} and \hypref{hyp:space} have the Helly number at least $N+1=\lceil c_0/\nu\rceil$.
\end{remark}

\begin{remark}[Covering Versus Helly]\label{rem:covering}
\autoref{thm:slow} and \autoref{rem:equal} separate two regimes of cooperation. For $\nu\ge1$, the outcome is decided by the anchored Helly theorem, and $d$ pursuers suffice. For $\nu<1$, the dominance regions are complements of compact sets (proof of \proppartref{lem:trichotomy}{part:tri-i}), \autoref{lem:static} is not available, and sufficiently slow pursuers win by covering: they build a fence, whose size grows at least like $1/\nu$ for equal capture radii and is unbounded at every fixed $\nu\le\frac{1}{10}$ for unequal ones. This explains the coverage control of~\cite{rivera2024pursuer} and the defender counts that grow as the defenders slow down in~\cite{wang2026winning}. Whether $h(\Gfrak_d^{(\nu)})$ is finite for $\nu\in(\frac{1}{10},1)$, and whether the Helly number of the games with equal capture radii is finite for a fixed $\nu\in(0,1)$, are open.
\end{remark}

\begin{table*}[!t]
\caption{Helly Numbers When One Convexity Hypothesis Is Dropped}
\label{tab:beyond}
\centering
\footnotesize
\renewcommand{\arraystretch}{1.25}
\newcolumntype{L}[1]{>{\raggedright\arraybackslash}p{#1}}
\begin{tabular}{@{}L{2.6cm}L{4.2cm}L{3.2cm}L{4.0cm}L{1.6cm}@{}}
\hline\hline
Hypothesis dropped & Dominance regions and target & Helly number & Mechanism & Result\\
\hline
none & convex $A_i$, convex $\Omega$ & $=d+1$ & anchored Helly theorem & \autoref{thm:helly}\\
\hypref{hyp:speed}: $\nu<1$ & $A_i$ complement of a compact set & $+\infty$ for $\nu\le\frac{1}{10}$; $\ge\lceil c_0/\nu\rceil$ for equal $r_i$ ($d=2$) & covering by a fence & \autoref{thm:slow}, \autoref{rem:equal}\\
\hypref{hyp:target}: $\Omega=\bigcup_{k\le K}\Omega_k$ & convex $A_i$, union of $K$ closed convex sets & $=Kd+1$ & one Helly bound per $\Omega_k$ & \autoref{thm:unions}\\
\hypref{hyp:space}: $h_o$ obstacles & convex $\Omega$, $\Omega\cap F$ cut into $h_o+1$ components & $\ge h_o+2$ ($d=2$); $+\infty$ over $h_o$ & covering of the components & \autoref{thm:obstacles}\\
\hline\hline
\end{tabular}
\end{table*}

The second relaxation concerns the target. Let $\Gfrak_d^K$ be the class of games satisfying the hypotheses of $\Gfrak_d$ with \hypref{hyp:target} replaced by $\Omega=\bigcup_{k=1}^{K}\Omega_k$, where every $\Omega_k$ is nonempty, closed and convex.

\begin{theorem}[Target Unions]\label{thm:unions}
Let $\Gcal\in\Gfrak_d^K$. Then the following statements hold.
\begin{propositionparts}
\item\label{part:tu-i} \textit{Coalitions.} For every $\bX\in\Wcal_{\Pcal}$, every inclusion-minimal winning coalition is a union $C=\bigcup_{k=1}^{K}C_k$ with $|C_k|\le d$ and $\Dcal_{C_k}(\bX)\cap\Omega_k=\emptyset$; hence $|C|\le Kd$.
\item\label{part:tu-ii} \textit{Value.} The value is a min--max of subgame values:
\begin{equation}\label{eq:minmaxA}
V_{\Pcal}(\bX)=\min_{1\le k\le K}\ \max_{|C|\le d}\ \dist\big(\cl{\Dcal_C(\bX)},\Omega_k\big),
\end{equation}
and it equals $\max_{|C|\le Kd}V_C(\bX)$.
\item\label{part:tu-iii} \textit{Tightness.} For all $d\ge2$ and $K\ge1$, there exist $\bar\nu>1$, a target region and a state $\bX^0$ such that, for every $\nu\in[1,\bar\nu)$, the game in $\Gfrak_d^K$ with $\nu_i=\nu$ and $r_i=0$ satisfies $\kappa(\Gcal,\bX^0)=Kd$.
\end{propositionparts}
Consequently, $h(\Gfrak_d^K)=Kd+1$.
\end{theorem}

\begin{proof}
\partref{part:tu-i} \autoref{lem:static} uses $\Omega$ only through $\Dcal_C\cap\Omega$ and its closedness, so that $\bX\in\Wcal_C$ if and only if $\Dcal_C(\bX)\cap\Omega_k=\emptyset$ for all $k$. For an inclusion-minimal winning $C$ and every $k$, \autoref{lem:helly} with $K_0=\Omega_k$ yields $C_k\subseteq C$ with $|C_k|\le d$ and $\Dcal_{C_k}\cap\Omega_k=\emptyset$. The union $C'=\bigcup_kC_k$ satisfies $\Dcal_{C'}\cap\Omega_k\subseteq\Dcal_{C_k}\cap\Omega_k=\emptyset$ for all $k$, so that $C'$ wins and $C'=C$.

\partref{part:tu-ii} Since the union is finite, $V_C=\dist(\cl{\Dcal_C},\Omega)=\min_k\dist(\cl{\Dcal_C},\Omega_k)$. For each $k$, the proof of \autoref{thm:envelope}\partref{part:ve-i} with $\Omega_k$ in place of $\Omega$ gives $\dist(\cl{\Dcal_{\Pcal}},\Omega_k)=\max_{|C|\le d}\dist(\cl{\Dcal_C},\Omega_k)$, which is \eqref{eq:minmaxA}. Let $C_k$ attain the inner maximum and $C^*=\bigcup_kC_k$, so that $|C^*|\le Kd$. Then $V_{\Pcal}\ge\max_{|C|\le Kd}V_C\ge V_{C^*}=\min_k\dist(\cl{\Dcal_{C^*}},\Omega_k)\ge\min_k\dist(\cl{\Dcal_{C_k}},\Omega_k)=V_{\Pcal}$, where the first inequality follows from $\Dcal_{\Pcal}\subseteq\Dcal_C$ and the last equality is \eqref{eq:minmaxA}.

\partref{part:tu-iii} \Step{Construction.} Let $\bw_1,\dots,\bw_K\in\Sph$ be distinct, $\gamma=\min_{k\neq l}(1-\bw_k^{\top}\bw_l)>0$ ($\gamma=1$ if $K=1$), and $\epsilon\in(0,\gamma)$. For each $k$, let $\mathbf{f}_{k,1},\dots,\mathbf{f}_{k,d}$ be the unit vertices of a regular simplex in $\bw_k^{\perp}$ centered at $\mathbf{0}$, so that $\sum_i\mathbf{f}_{k,i}=\mathbf{0}$, and let $\bu_{k,i}=(\bw_k+\epsilon\mathbf{f}_{k,i})/\sqrt{1+\epsilon^2}$ and $\bv_k=\frac{s}{2}\sqrt{1+\epsilon^2}\,\bw_k$ with $s>0$. Place $E$ at $\mathbf{0}$ and $P_{k,i}$ at $s\bu_{k,i}$ with $\nu_{k,i}=1$ and $r_{k,i}=0$, so that $A_{k,i}=\{\bz\mid\bu_{k,i}^{\top}\bz<s/2\}$. The vectors $\bw_k+\epsilon\mathbf{f}_{k,i}$, $i=1,\dots,d$, are linearly independent because the vertices of a simplex are affinely independent, so that $U_k=[\bu_{k,1},\dots,\bu_{k,d}]$ is nonsingular, and $\bw_k^{\perp}\perp\bw_k$ gives
\begin{subequations}\label{eq:apex}
\begin{align}
\bu_{k,i}^{\top}\bv_k&=\frac{s}{2},\label{eq:apexA}\\
\bu_{l,j}^{\top}\bv_k&=\frac{s}{2}\big(\bw_l^{\top}\bw_k+\epsilon\mathbf{f}_{l,j}^{\top}\bw_k\big)\le\frac{s}{2}(1-\gamma+\epsilon),\quad l\neq k.\label{eq:apexB}
\end{align}
\end{subequations}
Also, $\bw_k=\mu\sum_i\bu_{k,i}$ with $\mu=\sqrt{1+\epsilon^2}/d$. Let $\mathbf{b}_i\in\Rbb^d$ have the entry $1$ at $i$ and $-\frac{1}{2d}$ elsewhere, $\be_{k,i}=U_k^{-\top}\mathbf{b}_i$, and $\Omega_k=\conv\{\bv_k+\tau\be_{k,i}\mid i=1,\dots,d\}$ with $\tau>0$ such that $\tau\max_i\|\be_{k,i}\|<\frac{s}{2}(\gamma-\epsilon)$. Thus $\bw_k^{\top}\be_{k,i}=\mu\,\bone^{\top}\mathbf{b}_i=\mu\frac{d+1}{2d}>0$.

\Step{The whole team wins.} For $\bz\in\Dcal_{\{(k,1),\dots,(k,d)\}}$, $\bw_k^{\top}\bz=\mu\sum_i\bu_{k,i}^{\top}\bz<\mu d\frac{s}{2}=\bw_k^{\top}\bv_k$, whereas every vertex of $\Omega_k$, and hence $\Omega_k$, lies in $\{\bw_k^{\top}\bz>\bw_k^{\top}\bv_k\}$. Thus each cluster alone keeps the evader from its $\Omega_k$, $\Dcal_{\Pcal}\cap\Omega=\emptyset$, and $\bX^0\in\Wcal_{\Pcal}$ by \autoref{lem:static}; also $\mathbf{0}\notin\Omega$.

\Step{No smaller coalition wins.} Let $\bq=\bv_k+\tau\be_{k,i}\in\Omega_k$. By \eqref{eq:apexA}, $\bu_{k,l}^{\top}\bq=\frac{s}{2}-\frac{\tau}{2d}<\frac{s}{2}$ for $l\neq i$, and, by \eqref{eq:apexB} and the choice of $\tau$, $\bu_{l,j}^{\top}\bq<\frac{s}{2}$ for $l\neq k$. Hence $\bq\in\Dcal_{\Pcal\setminus\{(k,i)\}}\cap\Omega$, and every coalition of $Kd-1$ pursuers loses.

\Step{Faster pursuers.} For $\nu\ge1$ and $r_{k,i}=0$, expanding \eqref{eq:potential} gives $A_{k,i}^{\nu}=\{\bz\mid\bu_{k,i}^{\top}\bz<\frac{s}{2}-\frac{\nu^2-1}{2s}\|\bz\|^2\}\subseteq A_{k,i}$, so that every cluster still keeps the evader from its $\Omega_k$, and the finitely many strict inequalities $\bu_{l,j}^{\top}\bq<\frac{s}{2}$ used above persist for all $\nu\in[1,\bar\nu)$ with some $\bar\nu>1$. Hence $\kappa(\Gcal,\bX^0)=Kd$ for these $\nu$, and, with \partref{part:tu-i}, $h(\Gfrak_d^K)=Kd+1$. The proof is completed.
\end{proof}

The same counting governs terminal costs whose sublevel sets are not convex, which is the setting of the convexity relaxation in~\cite{huang2026value}.

\begin{corollary}[Nonconvex Terminal Costs]\label{cor:nonconvex}
Consider a reach--avoid game in $\Rbb^d$ and a state $\bX$, and suppose that there exist convex sets $A_i(\bX)$, $i\in\Pcal$, with a common point such that $V_C(\bX)=\inf\{g(\bz)\mid\bz\in\bigcap_{i\in C}A_i(\bX)\}$ for every coalition $C$, where every sublevel set $\{\bz\mid g(\bz)\le\delta\}$, $\delta\in\Rbb$, is a union of at most $K$ convex sets. Then
\begin{equation}\label{eq:nonconvexenv}
V_{\Pcal}(\bX)=\max_{C\subseteq\Pcal,\ |C|\le Kd}V_C(\bX),
\end{equation}
and the bound $Kd$ cannot be lowered in general.
\end{corollary}

\begin{proof}
Since $\bigcap_{i\in\Pcal}A_i\subseteq\bigcap_{i\in C}A_i$, $V_C\le V_{\Pcal}$ for every $C$. Let $\delta<V_{\Pcal}(\bX)$ and write $\{g\le\delta\}=\bigcup_{k=1}^{K}S_k$ with convex $S_k$, some possibly empty. Then $S_k\cap\bigcap_{i\in\Pcal}A_i=\emptyset$ for every $k$, and \autoref{lem:helly} with $K_0=S_k$ yields $C_k$ with $|C_k|\le d$ and $S_k\cap\bigcap_{i\in C_k}A_i=\emptyset$ ($C_k=\emptyset$ if $S_k=\emptyset$). The coalition $C_\delta=\bigcup_kC_k$ has $|C_\delta|\le Kd$ and $\{g\le\delta\}\cap\bigcap_{i\in C_\delta}A_i=\emptyset$, i.e., $V_{C_\delta}\ge\delta$. Letting $\delta\uparrow V_{\Pcal}$ along a sequence on which $C_\delta$ is constant gives \eqref{eq:nonconvexenv}. For $g=\dist(\cdot,\Omega)$ with $\Omega$ as in \autoref{thm:unions}\partref{part:tu-iii}, the sublevel sets are unions of $K$ convex sets, $V_{\Pcal}(\bX^0)\ge\tau\mu\frac{d+1}{2d}>0$ because $\Omega_k$ lies at this distance beyond the half-space $\{\bw_k^{\top}\bz\le\bw_k^{\top}\bv_k\}\supseteq\cl{\Dcal_{\Pcal}}$, whereas every coalition of fewer than $Kd$ pursuers has the value $0$; hence $Kd$ cannot be lowered. The proof is completed.
\end{proof}

\autoref{cor:nonconvex} quantifies the relaxation of~\cite{huang2026value}: the number of pursuers that carry the value grows from $d$ to $Kd$, where $K$ measures the nonconvexity of the sublevel sets.

\begin{remark}[Subregions and Lifelines]\label{rem:subregions}
For $d=2$ and $N_g$ goal subregions, \autoref{thm:unions}\partref{part:tu-i} gives the bound $2N_g$ of~\cite[Lem.~2]{yan2026pursuit} for the exact coalitions, and \partref{part:tu-iii}, with $\nu$ slightly above $1$ as admitted in~\cite{yan2026pursuit}, shows that it cannot be improved. The two lifelines of~\cite{xu2025optimal} form a union of $K=2$ half-planes, so that at most $2d=4$ pursuers no slower than the evader are ever needed against one evader. The min--max \eqref{eq:minmaxA} expresses that the evader chooses the most favorable component, as observed in~\cite{xu2025optimal,yan2026pursuit}.
\end{remark}

The third relaxation concerns the space. Let $\Gfrak_2^{[h_o]}$ be the class of planar games satisfying \hypref{hyp:speed} and \hypref{hyp:target}, played in a connected $F=\Rbb^2\setminus\bigcup_{l=1}^{h_o}O_l$ with closed convex obstacles $O_l$ and the geodesic capture of \eqref{eq:geodesic}. In the following construction, the obstacles cut a convex target into components, so that $\Omega\cap F$ is no longer convex; this is the mechanism by which they raise the Helly number.

\begin{theorem}[Obstacle Topology]\label{thm:obstacles}
Let $m\ge2$, $\nu\in[1,2)$, $r>0$, $w=\sqrt2\,r$ and $\bar s=\sqrt{(mw/2)^2+r^2}$, and let $\ell,H>0$ satisfy
\begin{subequations}\label{eq:slotcond}
\begin{align}
(2-\nu)\,\ell&>r-\tfrac{w}{2}+\nu\bar s,\label{eq:slotA}\\
2H&>r-\tfrac{w}{2}+\nu(\bar s+\ell).\label{eq:slotB}
\end{align}
\end{subequations}
Let $\Omega=[0,mw]\times[0,w]$, let the obstacles be the walls $O_k=\{kw\}\times[-H,w+\ell]$, $k=1,\dots,m-1$, place $P_k$ at $\bg_k=\big((k-\frac12)w,\frac{w}{2}\big)$ with $r_k=r$ and $\nu_k=\nu$, $k=1,\dots,m$, and the evader at $\bx_E^0=\big(\frac{mw}{2},w+\ell+r\big)$. Then the following statements hold.
\begin{propositionparts}
\item\label{part:ot-i} \textit{Covering.} $\Omega\cap F$ has $m$ components, and the whole team wins: $\bX^0\in\Wcal_{\Pcal}$.
\item\label{part:ot-ii} \textit{Escape.} $\bX^0\in\Wcal^E_{\Pcal\setminus\{k\}}$ for all $k$. Hence $\kappa(\Gcal,\bX^0)=m=h_o+1$.
\item\label{part:ot-iii} \textit{Growth.} $h(\Gfrak_2^{[h_o]})\ge h_o+2$ for every $h_o\ge1$; in particular, two convex obstacles raise the Helly number above the value $d+1=3$ of \autoref{thm:helly}, and planar games with convex targets, \hypref{hyp:speed} and finitely many convex obstacles have the Helly number $+\infty$.
\end{propositionparts}
\end{theorem}

\begin{proof}
\Step{Step 1 (Covering).} The walls split $\Omega\cap F$ into the $m$ convex pieces $\Pi_k=\Omega\cap\{(k-1)w<x<kw\}$, with the outer sides $x=0$ and $x=mw$ included in $\Pi_1$ and $\Pi_m$. The square of side $w=\sqrt2\,r$ has the circumradius $r$, and the segment from $\bg_k$ to any $\bz\in\Pi_k$ lies in $\Pi_k\subseteq F$, so that $d_F(\bg_k,\bz)\le r$ and $\Omega\cap F\subseteq K_{\Pcal}$. Every path to $\Omega\cap F$ ends in $K_{\Pcal}$, and \proppartref{lem:clearance}{part:cf-ii} gives \partref{part:ot-i}.

\Step{Step 2 (Separation).} Let $j\neq k$, and let $\by=(y_1,y_2)\in F$ lie in the slot of $\Pi_k$ or above the walls. A path in $F$ from $\bg_j$ to $\by$ either reaches the ordinate $y_2\ge w+\ell$ or, to pass from one slot to another, crosses a line $x=k'w$ at an ordinate above $w+\ell$ or below $-H$. Counting the vertical displacement only,
\begin{equation}\label{eq:slotsep}
d_F(\bg_j,\by)\ge\min\Big\{\ell+\tfrac{w}{2}+(w+\ell-y_2)^+,\ \ 2H+\tfrac{w}{2}+y_2\Big\}.
\end{equation}

\Step{Step 3 (Escape).} Fix $k$, let $\ba_k=((k-\frac12)w,w+\ell)$ and $\bz_k=((k-\frac12)w,w)\in\Pi_k$, and let $\gamma_k$ consist of the segments $[\bx_E^0,\ba_k]$, which lies above the walls, and $[\ba_k,\bz_k]$, of the lengths $s_1\le\bar s$ and $\ell$. On the first segment, \eqref{eq:slotsep}, $\nu\ge1$ and \eqref{eq:slotA} give $d_F(\bg_j,\gamma_k(s))\ge\ell+\frac{w}{2}\ge(2-\nu)\ell+\frac{w}{2}>r+\nu\bar s\ge r+\nu s$. On the second segment, $y_2=w+\ell-(s-s_1)$, and the two terms of \eqref{eq:slotsep} exceed $r+\nu s$ because, by $\nu\ge1$, \eqref{eq:slotA} and \eqref{eq:slotB}, $\ell+\frac{w}{2}+(s-s_1)-(r+\nu s)\ge(2-\nu)\ell-(r-\frac{w}{2}+\nu\bar s)>0$ and $2H+\frac{w}{2}+y_2-(r+\nu s)\ge2H+\frac{3w}{2}-r-\nu(\bar s+\ell)>0$, where the left sides are smallest at $s=s_1+\ell$. Hence \eqref{eq:clearance} holds for every $j\neq k$, and \proppartref{lem:clearance}{part:cf-i} gives $\bX^0\in\Wcal^E_{\Pcal\setminus\{k\}}$; by \eqref{eq:monotone}, $\kappa(\Gcal,\bX^0)=m$.

\Step{Step 4 (Growth).} The construction uses $h_o=m-1$ convex obstacles and satisfies \hypref{hyp:speed}, \hypref{hyp:target}, so that $h(\Gfrak_2^{[h_o]})\ge m+1=h_o+2$. The proof is completed.
\end{proof}

\begin{remark}[Open Upper Bounds]\label{rem:openbounds}
In the construction of \autoref{thm:obstacles}, the coalition number equals the number of components that the obstacles cut from the convex target; the walls may be thickened to rectangles narrower than $w$ without changing the proof, $\nu<2$ is needed only for \eqref{eq:slotA}, and, with the walls $\{kw\}\times[-H,w+\ell]\times\Rbb^{d-2}$, $\Omega=[0,mw]\times[0,w]^{d-1}$ and $w=2r/\sqrt d$, the proof applies in $\Rbb^d$, since \eqref{eq:slotsep} uses only the second coordinate. Whether obstacles that do not meet $\Omega$, so that $\Omega\cap F=\Omega$ remains convex, can raise the Helly number above $d+1$ is open; in constructions of the type of \autoref{thm:obstacles}, the pursuers could then move between the slots through $\Omega$. With obstacles, the geodesic dominance regions are in general not convex, and the non-expansion of \autoref{lem:static} is not available, so that an upper bound on $h(\Gfrak_2^{[h_o]})$ remains open. Topological Helly theorems, which bound the Helly number of families whose intersections have bounded topological complexity~\cite{kalai2008leray}, are the natural candidates for such bounds.
\end{remark}

\begin{figure}[!t]
\centerline{\includegraphics[width=0.88\columnwidth]{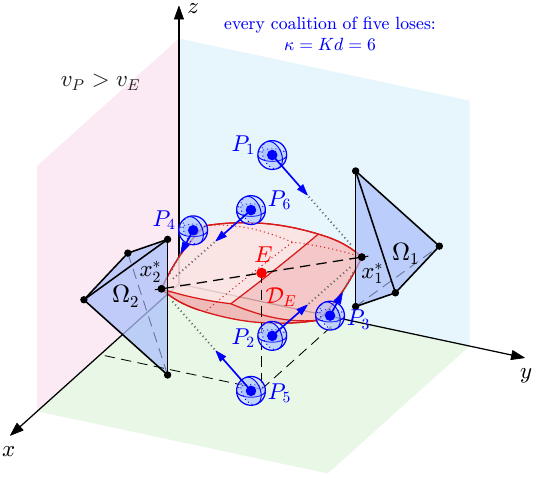}}
\caption{\autoref{ex:beyond}: \autoref{thm:unions} in $\Rbb^3$ with $K=2$ ($v_i=1.5$, $v_E=1.3$, $r_i=0.4$); the spheres are the capture balls, and the other line styles are those of Fig.~\ref{fig:model}. The target is the union of the tetrahedra $\Omega_1$ and $\Omega_2$ on opposite sides of $E$. The corner $\bx_k^*$ of $\Dcal_E$ that faces $\Omega_k$ is formed by the cluster $\{P_{3k-2},P_{3k-1},P_{3k}\}$, which keeps the evader away from $\Omega_k$ but not from the other component. The team wins, and every coalition of five pursuers loses: $\kappa=Kd=6$.}
\label{fig:unions3d}
\end{figure}

\begin{example}[Beyond Convexity]\label{ex:beyond}
The construction of \autoref{thm:obstacles} is confirmed numerically: with $m=3$, $r=0.9$, $\nu=1.5/1.3$ and $\ell=H=3.4$, the conditions \eqref{eq:slotA} and \eqref{eq:slotB} hold with the margin $0.178$, and the bound \eqref{eq:slotsep} exceeds $r+\nu s$ along every escape path by at least $0.814$; two walls thus force three pursuers, one more than the $d=2$ of the obstacle-free plane. Fig.~\ref{fig:unions3d} shows that the bound $Kd$ of \autoref{thm:unions} is also attained by pursuers markedly faster than the evader with positive capture radii, far from the nearly half-space regions of \partref{part:tu-iii}. Let $d=3$, $K=2$, $v_i=1.5$, $v_E=1.3$, $r_i=0.4$ and $\bx_E=(5,5,3.6)$, let $\Omega_1$ be the tetrahedron with the vertices $(1.9,6.4,5.7)$, $(1.9,6.4,1.5)$, $(4.5,8.9,3.6)$ and $(1.3,8.7,3.6)$, let $\Omega_2$ be that with the vertices $(5.5,1.1,3.6)$, $(8.1,3.6,1.5)$, $(8.1,3.6,5.7)$ and $(8.7,1.3,3.6)$, and let $\bx_{P_1}=(3.3,4.5,6.4)$, $\bx_{P_2}=(3.3,4.5,0.8)$, $\bx_{P_3}=(6.6,7.9,3.6)$, $\bx_{P_4}=(3.4,2.1,3.6)$, $\bx_{P_5}=(6.7,5.5,0.8)$ and $\bx_{P_6}=(6.7,5.5,6.4)$. The clusters $C_1=\{P_1,P_2,P_3\}$ and $C_2=\{P_4,P_5,P_6\}$ form the corners $\bx_1^*$ and $\bx_2^*$ of $\Dcal_E$, at the distance $0.195$ from $\Omega_1$ and $\Omega_2$, respectively, each with three positive multipliers in \eqref{eq:basismult}. A direct check of all coalitions confirms that the team of six wins, whereas every coalition $C$ of five pursuers leaves a point $\bz\in\Omega$ with $\min_{i\in C}\varphi_i(\bz;\bX)\ge0.330$; hence $\kappa=Kd=6$. \autoref{tab:beyond} summarizes the three relaxations.
\end{example}

\section{Conclusion}\label{sec:conclusion}
This paper introduced Helly numbers into multiplayer reach--avoid games and, with the HeRA framework, answered why winning coalitions of pursuers are small and when they are not. For pursuers no slower than the evader in a space without obstacles, the minimal winning coalitions are exactly the minimal non-faces of the dominance nerve, and, for a convex target, the Helly number equals $d+1$ in $\Rbb^d$ for every speed ratio not less than one, so that the value is the upper envelope of the values of small subgames, is secured by one basis along the saddle-point trajectory, and the assignment is a set packing problem. Each hypothesis is necessary in every dimension: the Helly number is infinite at every fixed speed ratio $\nu\le\frac{1}{10}$, equals $Kd+1$ for $K$ convex targets, and grows without bound with the number of components into which obstacles cut the target. The published coalition bounds, exact or certified, are thus instances of a single combinatorial fact, which, by \autoref{cor:abstract}, extends to every game whose winning coalitions admit convex certificates, whatever the dynamics and the information pattern. For applications, the results suggest a two-level design: a basis of at most $d$ pursuers for each evader, computed once and kept along optimal play, and a set packing of these bases across the evaders. The results assume simple motion. The Helly number for $\nu\in(\frac{1}{10},1)$, for slow pursuers with equal capture radii and for obstacles that leave the target convex, as well as upper bounds among obstacles, remain open; topological and fractional Helly theorems~\cite{kalai2008leray,barany2022helly}, players with inertia~\cite{li2025isochron} and limited sensing~\cite{ma2026cooperative} are directions for future work.

\bibliographystyle{IEEEtranDOI}
\bibliography{refs,refs_tac4}

\begingroup
\makeatletter
\def\@IEEEBIOskipN{8pt}
\def\@IEEEBIOphotodepth{1.15in}
\def\@IEEEBIOhangdepth{1.15in}
\makeatother
\begin{IEEEbiography}[{\includegraphics[width=1in,height=1.15in,keepaspectratio]{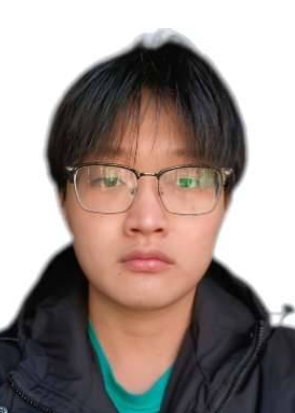}}]{Taotao Zhao}
(Student Member, IEEE) is pursuing the M.S. degree in systems science with the Institute of Systems Science and the School of Automation, Qingdao University, Qingdao, China, and is a student member of the IEEE Control Systems Society. Current research interests include differential games, pursuit--evasion, active target defense, and Hamilton--Jacobi methods for designing feedback strategies in multiagent systems.
\end{IEEEbiography}

\begin{IEEEbiography}[{\includegraphics[width=1in,height=1.15in,keepaspectratio]{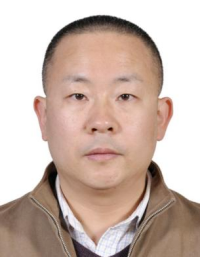}}]{Zhijian Ji}
(Senior Member, IEEE) received the M.S. degree in applied mathematics from Ocean University of China, Qingdao, China, in 1998 and the Ph.D. degree in control theory and control engineering from Peking University, Beijing, China, in 2005. Zhijian Ji is a Professor with the Institute of Systems Science and the School of Automation, Qingdao University. Current research interests include multiagent systems, switched and hybrid systems, networked control, and distributed coordination.
\end{IEEEbiography}
\vfill
\endgroup

\end{document}